\documentclass[aoas, preprint]{imsart}

\RequirePackage{amsthm,amsmath,amsfonts,amssymb}
\usepackage{graphicx}
\usepackage{silence}
\usepackage{subcaption}
\usepackage{caption}
\usepackage{siunitx}
\usepackage{algorithm}
\usepackage{algorithmic}
\usepackage{type1cm}

\DeclareFontShape{T1}{ptm}{m}{scit}{<->ssub*ptm/m/sc}{}
\RequirePackage[authoryear]{natbib}
\usepackage{booktabs}
\usepackage{hyperref}
\usepackage{cleveref}

\startlocaldefs
\theoremstyle{plain}

\newtheorem{proposition}{Proposition}

\DeclareMathOperator*{\argmin}{arg\,min}
\DeclareMathOperator{\E}{\mathbb{E}}
\newcommand{\KL}[2]{D_{\mathrm{KL}}\mathopen{}\left(#1\,\middle\|\,#2\right)}

\endlocaldefs

\begin{document}

\begin{frontmatter}
\title{Simulation-Based Expectation--Maximization with Diffusion Models for Inferring Structured Backgrounds in Astronomical Images}
\runtitle{Simulation-Based EM for Astronomical Backgrounds}

\begin{aug}
  \author[A]{\fnms{Gabriel} \snm{Patr\'on}\ead[label=e1]{gapatron@umich.edu}\orcid{0009-0005-5913-6169}}
  \and
  \author[A]{\fnms{Jeffrey} \snm{Regier}\ead[label=e2]{regier@umich.edu}\orcid{0000-0002-1472-5235}}
  \address[A]{Department of Statistics, University of Michigan\\
  \printead{e1}; \printead{e2}}
\end{aug}

\begin{abstract}
% Astronomical images record foreground light from stars and galaxies and background light from both terrestrial (e.g., reflected moonlight) and extraterrestrial sources (e.g., dust scattering).
Background estimation is a fundamental stage in astronomical image processing pipelines and is important for studying the interstellar medium (ISM).
Current background-estimation approaches make strong assumptions about the background's structure, limiting their ability to recover the background faithfully in the Galactic plane, where the ISM varies on small spatial scales and stars are dense.
We propose inferring the background with minimal assumptions about its structure, instead assuming the foreground component is fully specified.
To operationalize this assumption, we introduce a simulation-based expectation--maximization (EM) scheme that infers backgrounds using a fixed foreground simulator and a conditional diffusion model of the background, updated at each EM iteration.
In experiments with semi-synthetic data, the proposed method exhibits lower flux bias than three comparators and preserves the background's autocorrelation structure.
In optical images from the Dark Energy Camera Plane Survey (DECaPS) of the inner Galactic plane, with stellar crowding and diffuse structure that varies on small scales, we produce maps of the ISM that agree with far-infrared dust maps and extend to finer scales than far-infrared telescopes resolve.
\end{abstract}


\end{frontmatter}

\section{Introduction}
\begin{figure}[t]
  \centering
  \includegraphics[angle=90]{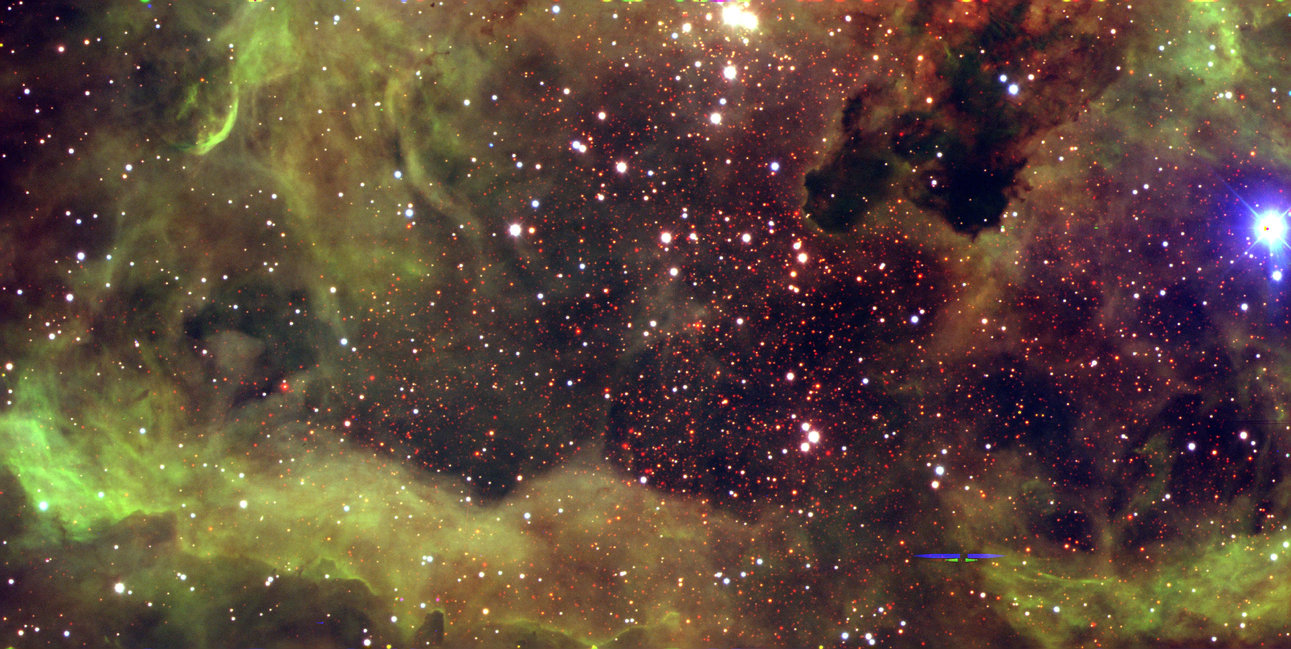}%
  \hspace{6pt}%
  \includegraphics[angle=90]{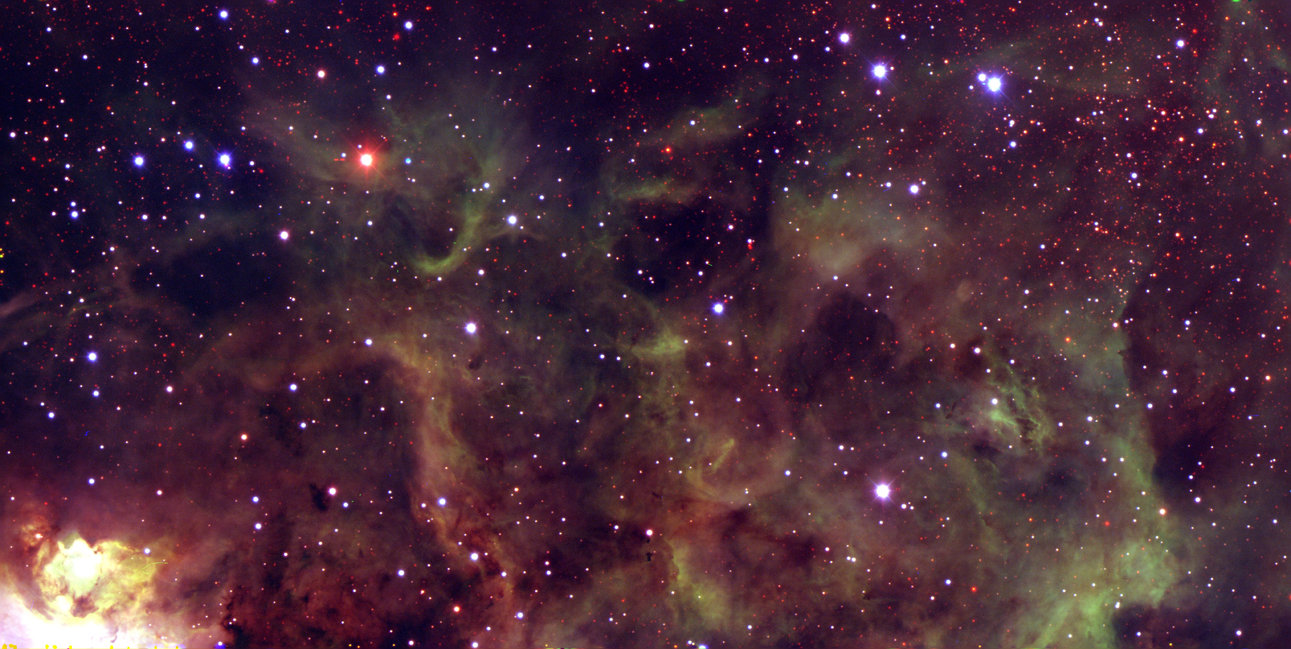}%
  \hspace{6pt}%
  \includegraphics[angle=90]{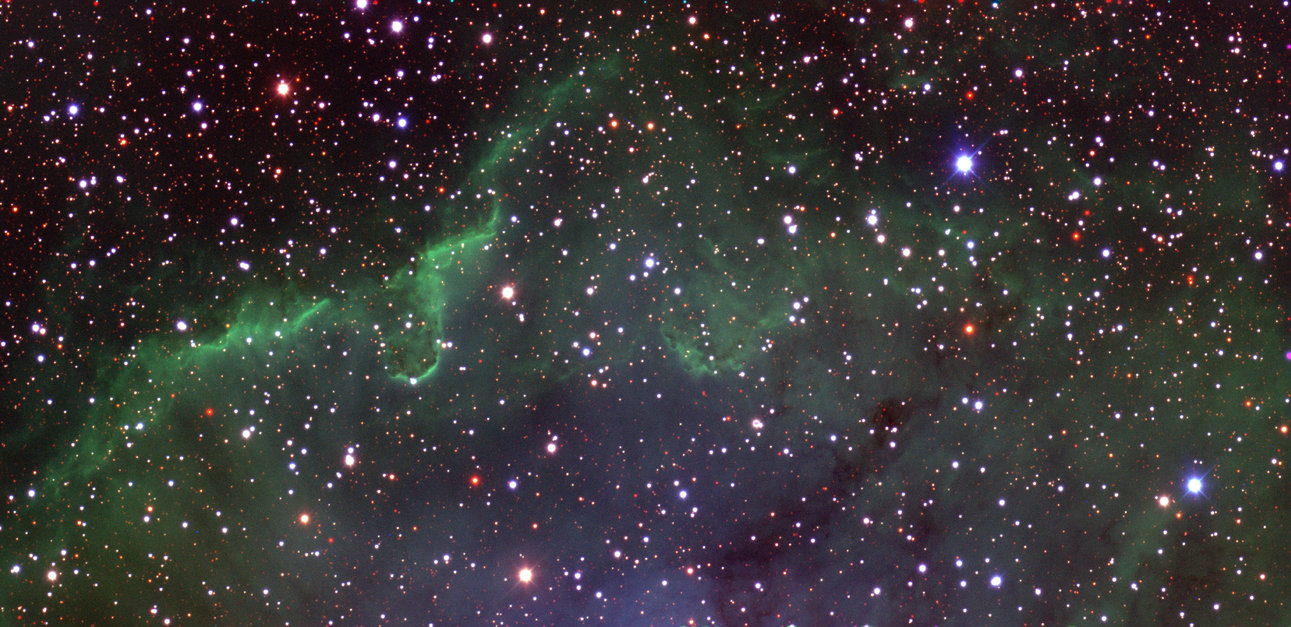}%
  \hspace{6pt}%
  \includegraphics[angle=90]{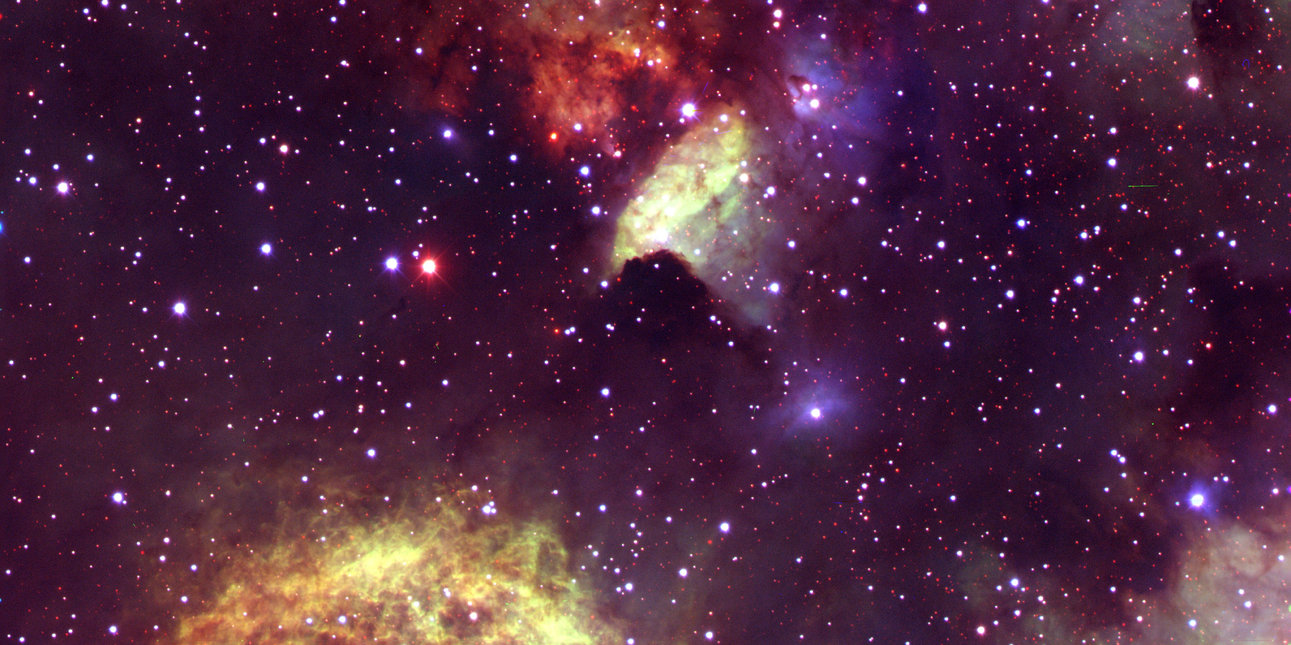}
  \caption{DECaPS fields. Complex astrophysical processes imprint characteristic spatial patterns on the observed light, producing structured backgrounds. These patterns show correlated morphology across a broad range of physical scales, making them challenging to model.}
  \label{fig:nebulae}
  \vspace{1pt}
    {\centering\footnotesize \textit{Image credits:} \href{https://decaps.rc.fas.harvard.edu/gallery.html}{Dark Energy Camera Plane Survey (DECaPS) team}.
    \par}
  
\end{figure}

Astronomical images record superimposed light from the \emph{foreground}, consisting of astronomical objects such as stars and galaxies, and a spatially varying \emph{background} \citep{saydjari2022photometry}.
Background light has multiple origins, both terrestrial and extraterrestrial.
Terrestrial sources include airglow; scattered moonlight and twilight; artificial light scattered in the atmosphere (\citealt{popowicz2015method}); and internal telescope/camera scatter, often near bright stars (\citealt{slater2009removing}).
Extraterrestrial sources include zodiacal light, the diffuse extragalactic background, diffuse Galactic light (starlight scattered by interstellar dust; \citealt{liu2023recipe}), and extended nebular emission from clouds of interstellar gas (\citealt{levenson1998panoramic}).
These components span a wide range of spatial scales: airglow, moonlight, twilight, zodiacal light, and extragalactic light are typically smooth across an image, while light from the interstellar medium (ISM) can vary on small spatial scales.
\Cref{fig:nebulae} exhibits a variety of spatially varying backgrounds.
Note that foreground and background describe components of the image, not necessarily their relative distances from the observer.

Background estimation is a fundamental step in analyzing astronomical images for two reasons.
First, background inference and removal precede photometric estimation, which evaluates the intensity and color of light sources \citep{bosch2018hyper,morganson2018dark,rubin2025lsst}.
Under an additive model of foreground and background, errors in the background generally lead to errors in the inferred foreground: an underestimated background is compensated for by overestimating astronomical objects' apparent brightnesses, and vice versa, and these errors can propagate into downstream scientific analysis \citep{liu2023recipe,poliakov2026analysis}.
Second, the latent background is scientifically interesting in its own right.
Its spatial structure carries information about the ISM, as shown by studies of far-infrared dust emission \citep{mivilledeschenes2007statistical} and dust-scattered Galactic light \citep{mivilledeschenes2016probing}.

The central difficulty in background estimation is that background structure varies at the same angular scales as astronomical objects; separating them requires more than simply distinguishing small-scale sources from a large-scale background. An effective foreground--background decomposition avoids assigning diffuse emission to astronomical objects and retaining source emission in the background estimate. The scale of modern surveys further motivates methods that can perform this separation efficiently across large image collections.

Background estimation is particularly challenging in the Galactic plane (the disk of the Milky Way, seen edge-on from Earth), where dense stellar fields and complex background emission can co-occur. Recovering both foreground and background components accurately from images of this region is scientifically valuable (\Cref{sec:background}).
Our focus is on estimation in this regime.

\paragraph*{Existing Approaches}
Most existing background-estimation methods make restrictive assumptions about the background's structure, typically assuming that its intensity changes gradually across space. These assumptions are problematic when the background structure is unknown, such as when the background is itself the object of study, as in our setting. One class of existing methods reconstructs backgrounds using local estimates and smoothness assumptions. These methods mask astronomical objects, then fit the remaining pixel intensities with smoothly varying background models based on robust statistics or simple primitives. For instance, Source Extractor (SExtractor; \citealt{bertin1996sextractor}) reconstructs the background using robust local statistics and filtering, \citet{blanton2011improved} apply spline fits to source-masked data, and \citet{bosch2018hyper} use polynomial fits on binned statistics that exclude detected sources. For methods that rely on spatial smoothness, the choice of scale or model flexibility creates a trade-off: coarser background estimates can suppress genuine background structure, whereas more flexible estimates can absorb source emission that survives masking or rejection. When foreground and background share structure on overlapping spatial scales, scale selection alone cannot resolve this trade-off satisfactorily.

A second category of mask-based approaches replaces smooth fitting with inpainting (image imputation), masking the source-contaminated pixels and reconstructing the background behind them by interpolating or predicting from surrounding pixels. Examples include interpolation over masked pixels \citep{popowicz2015method}, prediction from locally estimated pixel covariances \citep{saydjari2022photometry}, and reconstruction by a deep neural network \citep{madarasz2025deep}. Other general tools for reconstructing masked astronomical images include iterative median filtering \citep{vandokkum2024robust} and Fourier extrapolation under a band-limiting assumption \citep{cooray2020method}. Because both fitting and inpainting rely on source masking, their reconstructions depend heavily on the chosen masks and the remaining information. Larger masks reduce foreground contamination but discard nearby observations that could constrain the local background, whereas smaller masks retain more local data at the risk of foreground leakage.

To circumvent these limitations, alternative methods bypass masking by enforcing structural constraints directly on the background model. For example, some approaches use low-dimensional empirical background templates \citep{morganson2018dark}, while others use multiscale processing to simultaneously separate sources, filaments, and their underlying backgrounds \citep{menshchikov2021multiscale}. A drawback of these approaches is that rigid constraints on the background structure limit the fidelity of the estimates.

Other approaches treat astronomical images as probabilistic superpositions of foreground and background components and jointly infer their contributions. These methods distinguish the components by assuming properties of both the foreground and background. \citet{guglielmetti2009background} combine a spline model for the background with a nonnegative latent source contribution within a probabilistic mixture model. \citet{selig2015denoising} model photon observations using a superposition of spatially correlated diffuse emission and an a priori spatially uncorrelated point-like component, while \citet{pumpe2018denoising} extend this framework to components defined over multiple domains, such as position and energy. \citet{feder2023pcat} jointly infer a transdimensional point-source catalog together with diffuse components represented by spatial templates or a truncated Fourier basis. Such assumptions regularize an otherwise ambiguous decomposition but can bias the recovered components when their assumed structure does not adequately describe the true emission. Additionally, these probabilistic methods are often computationally expensive.

\paragraph*{Our Contributions}
We propose inferring the background with minimal assumptions about its structure, instead assuming the foreground component is fully specified. A simple argument involving characteristic functions, formalized in Appendix~A, shows that under an additive image model, specifying the foreground distribution is enough to identify the background distribution. For studies of the Galactic plane, making assumptions about the foreground rather than the background is appealing because the foreground consists almost exclusively of point sources (stars), which we can simulate with relative ease, whereas the background is complex due to the turbulence of the ISM (\Cref{sec:background}).
% Astronomical foregrounds can be simulated using source catalogs, empirical population distributions, point-spread function (PSF) estimates, and survey-specific image-formation models.

We operationalize these assumptions by introducing an expectation--maximization (EM) scheme that uses a fixed simulator of image foregrounds and a highly flexible conditional diffusion model to approximate a posterior distribution at each EM iteration (\Cref{sec:related-research,sec:em-destarring-methodology}).
Our method alternates between two steps. First, given observed contaminated images, it samples plausible latent backgrounds under the current model. Second, it injects simulated foregrounds into these recovered backgrounds to create contaminated synthetic images, which are then used to update the amortized posterior over backgrounds.
The unobserved background field serves as missing data, while the foreground simulator supplies nuisance variation.
Although posterior computation relies on a simulation-based approximation, we provide idealized conditions under which it coincides exactly with an E-step update.
Our method does not require precise catalog photometry for masking, nor does it rely on expensive per-sample optimization after training; estimates require only forward passes through a neural network.

In synthetic experiments with known complex background structure, we demonstrate the accuracy and calibration of diffusion models for approximating posteriors (\Cref{sec:simulations}).
We further show that the proposed method accurately estimates ground-truth backgrounds in controlled experiments, even under substantial initial misspecification.

We then analyze images from the Dark Energy Camera Plane Survey (DECaPS; \Cref{sec:background}) in which highly structured emission from dust and gas overlaps with dense stellar populations (\Cref{sec:appl-decaps}). In star-injection tests on a filamentary field, our background estimates yield the smallest flux-recovery bias at each of the five injected signal-to-noise ratio (SNR) levels among the four estimators compared. On simulated backgrounds with known power-spectrum slopes, they recover the true slope, whereas SExtractor distorts it. Comparisons of our reconstructed optical backgrounds with the Herschel infrared Galactic Plane Survey (Hi-GAL; \citealt{molinari2016higal}) dust thermal-emission maps reveal statistically significant anticorrelation in multiple fields, consistent with dust extinction. Together, these results suggest that single-band optical background reconstruction can recover dust-related structure in crowded regions of the Galactic plane.

Our approach has limitations: it relies on a fully specified foreground simulator, and errors in that simulator propagate into the inferred background distribution; it treats background and foreground as statistically independent; it lacks a general convergence guarantee unless the E- and M-steps are exact; and the inferred background mixes light scattered and extinguished by dust, line emission from ionized gas, and terrestrial sky light, which a single optical band cannot separate (\Cref{sec:discussion}).

\section{Galactic Plane Science with DECaPS}
\label{sec:background}

\begin{figure}[t]
    \centering

    \includegraphics[width=0.39\linewidth]
        {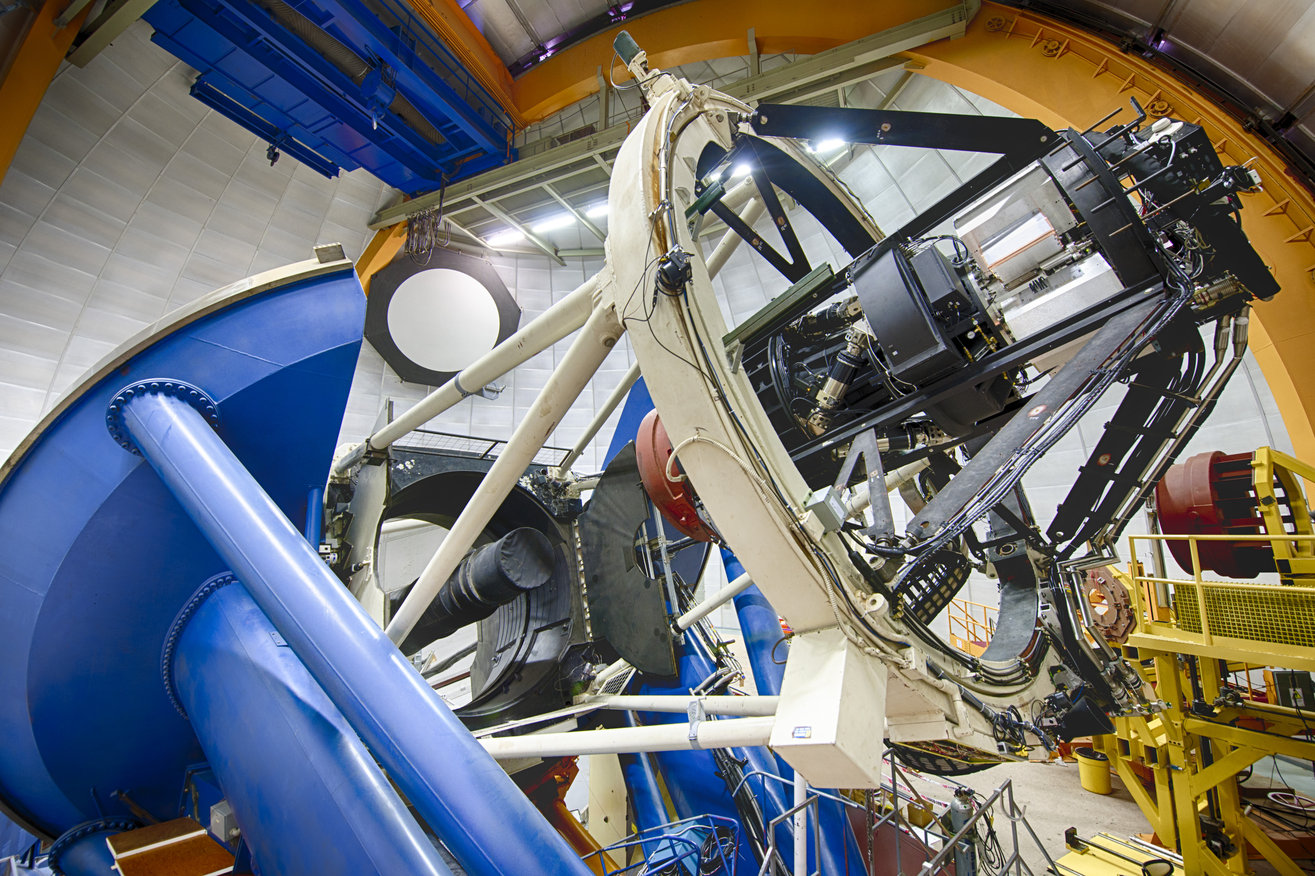}
    \hfill
    \includegraphics[width=0.21\linewidth]
        {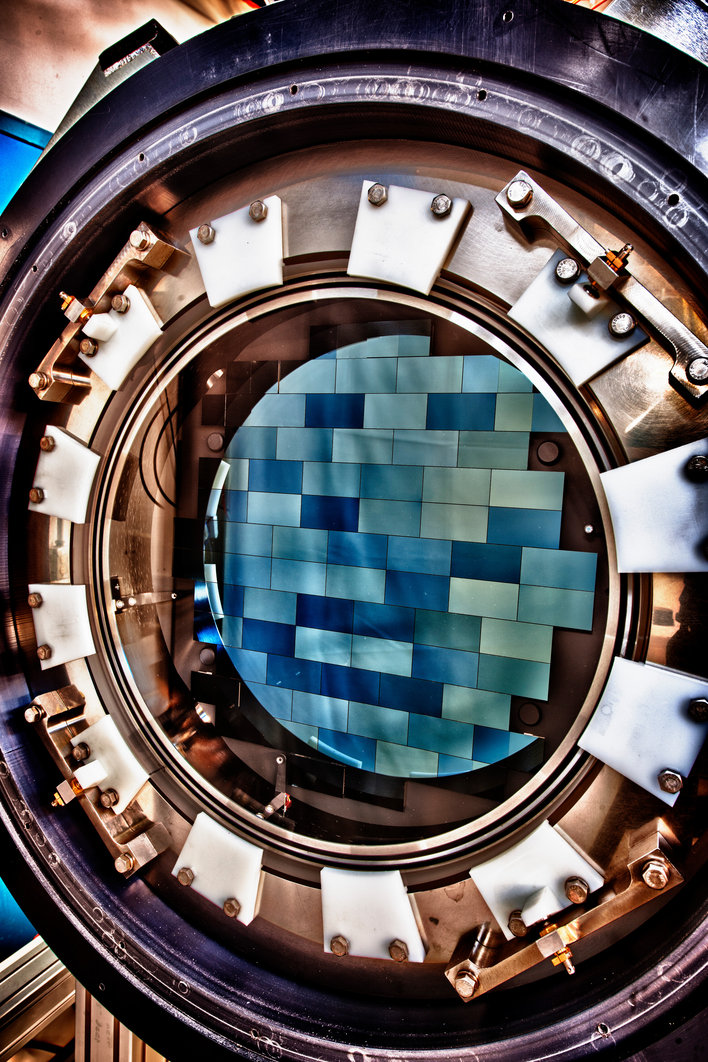}
    \hfill
    \includegraphics[width=0.38\linewidth]
        {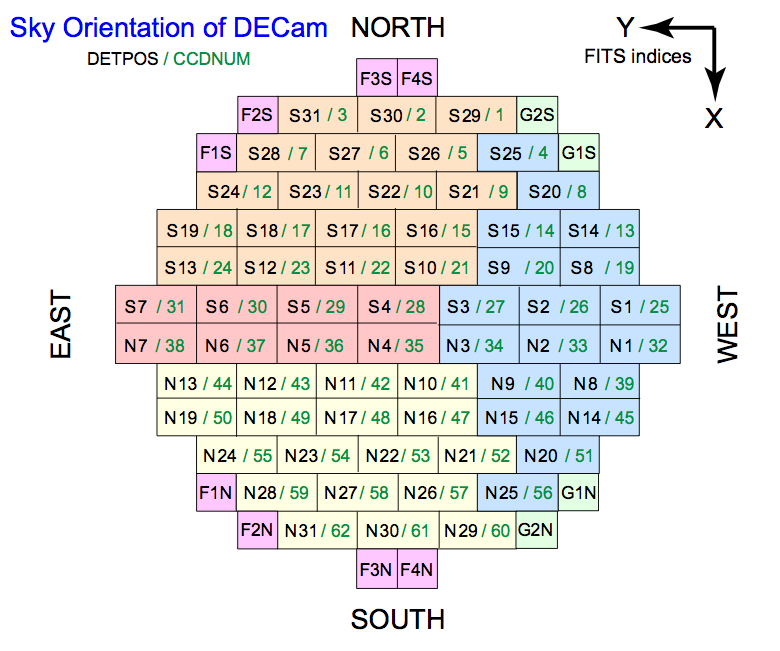}

    \caption{
        DECam instrument, focal plane, and sky footprint.
        Shown are DECam mounted at the Blanco 4-meter Telescope at Cerro Tololo Inter-American Observatory (left), the DECam focal plane, comprising 62 science charge-coupled devices (CCDs) together with guide and focus CCDs (middle), and the sky orientation and spatial footprint of the DECam focal-plane array (right).
    }
    \label{fig:motivating_application}
    \vspace{1pt}
    {\centering\footnotesize \textit{Image credits:} DOE/FNAL/DECam/R.~Hahn/CTIO/NOIRLab/NSF/AURA (left and middle); NSF NOIRLab (right).
    Used under CC BY 4.0; panels cropped, resized, and arranged by the authors.
    \par}
\end{figure}

\paragraph*{The Survey} DECaPS is a five-band (\textit{grizY}) optical and near-infrared survey covering approximately $2{,}700\,\mathrm{deg}^2$ of the southern Galactic plane, conducted using the Dark Energy Camera (DECam) on the V\'{\i}ctor M. Blanco 4-meter Telescope at Cerro Tololo Inter-American Observatory \citep{schlafly2018decam, saydjari2023dark}.
DECam (\Cref{fig:motivating_application}) has a field of view of approximately $3\,\mathrm{deg}^2$ and a pixel scale of $0.263''$ (arcseconds; $1''=1/3600$ degree) \citep{flaugher2015dark}, and typical DECaPS seeing (the angular width to which the atmosphere blurs a point source) is near $1''$.
By systematically mapping the Galactic disk's dense, dust-rich regions, DECaPS provides high-resolution photometry of billions of stars \citep{saydjari2023dark}.
These data enable detailed studies of the Galaxy's structure, stellar populations, and interstellar dust.
Across much of the survey, dense stellar populations overlap strongly structured diffuse emission, resulting in images with little separation between the spatial scales of compact sources and the background.
The standard workflow starts by recording exposures across a mosaic of $62$ science charge-coupled devices (CCDs).
The pipeline processes these raw frames, beginning with detector-level calibrations, including bias, dark, and flat-field corrections.
The workflow then executes background estimation and subtraction, artifact masking, astrometric and photometric calibration, source detection and deblending, and cataloging \citep{saydjari2023dark}.

\paragraph*{Stellar Science: The Background as Nuisance} For stellar science, the background is a nuisance: local background errors propagate directly into source detection and photometry. Photometric data-processing pipelines represent images as a combination of point-like and extended sources (stars and galaxies) and background components that vary on spatial scales larger than the point-spread function (PSF), the blurred image a telescope forms of a point source \citep[e.g.,][]{bertin1996sextractor}. Hence, when the diffuse component varies on scales close to the PSF, standard background estimation incorrectly models background structure. This problem is evident in wide-field optical surveys in the Galactic plane, where structured nebulosity can be absorbed into the catalog model as spurious point sources or can bias fluxes for real stars. For instance, early versions of the DECaPS pipeline adopted the same basic decomposition, with special handling for the subset of fields that exhibit substantial nebulosity; this motivated approaches such as automated flagging of nebulous regions \citep[Sec.~3.3]{schlafly2018decam} and subsequent corrections to photometry near nebulosity through statistical interpolation \citep{saydjari2023dark}. Because stellar optical colors encode both intrinsic stellar type and dust extinction, biases introduced by background mismodeling propagate into extinction estimates and dust maps, ultimately limiting the accuracy of stellar inferences for large-scale catalogs that rely on precise photometry \citep[e.g.,][]{green2019map}.

\paragraph*{ISM Science: The Background as Signal}
For ISM science, the background is the signal: a background estimate must preserve genuine diffuse structure across the resolved spatial scales rather than smoothing it away or replacing it with residual stellar structure. A background estimate can be right for one role and wrong for the other: it can be adequate for point-source photometry while distorting the diffuse morphology, or look plausible while retaining contamination that biases quantitative measurements.

Diffuse Galactic emission traces the distribution of dust and gas in the ISM and can be studied through spatial statistics across angular scales. The ISM is highly turbulent, continually driven by supernova explosions, stellar winds, and Galactic rotation \citep{elmegreen2004interstellar}. This turbulence is difficult to describe on a pixel-by-pixel basis, yet it often exhibits approximately scale-free statistical behavior: the variance of the intensity field, decomposed by angular scale or spatial frequency, follows an approximate power law over a finite range of scales \citep{mivilledeschenes2007statistical}. For an approximately stationary field, the power spectrum is the Fourier transform of the autocovariance function and describes how spatial variance is distributed across scales. The power-spectrum slope indicates astrophysical activity: a steep slope means large-scale structures dominate the field, whereas a flatter slope means power extends to smaller scales. Compact sources, such as foreground stars, add power at small scales, artificially flattening a steeper spectrum. Thus, measuring a field's power spectrum generally requires source removal.

Dust grains affect light in three ways. First, they absorb starlight and re-emit it at far-infrared wavelengths. Second, they scatter light from nearby stars, producing a faint optical glow called diffuse Galactic light. Third, they cause extinction, or the dimming of astronomical objects, by acting as wavelength-dependent filters \citep{schlegel1998maps}. Power-spectrum analyses of diffuse optical light have been carried out at intermediate to high Galactic latitudes \citep{mivilledeschenes2016probing, liu2025quantitative}. In the Galactic plane, stars, gas, and dust overlap densely, so reliable analysis requires distinguishing individual sources from spatially varying diffuse emission. Recovering the diffuse component would allow optical structure to be studied in fields where stellar contamination would otherwise dominate measurements at the same scales, and to be compared, at finer angular resolution, with far-infrared tracers of the same dust (DECaPS's $1''$ seeing vs.\ Hi-GAL's $18''$ resolution at \qty{250}{\um}; \citealt{molinari2016higal}).

\section{Preliminaries}
\label{sec:related-research}
This section reviews three ingredients of the proposed approach: diffusion models, their use for simulation-based inference, and EM. Diffusion-based inference will serve as an approximate E-step within variational EM.

\subsection{Diffusion Models}
\label{subsec:diffusion_models}
Diffusion models are probabilistic models that generate samples by simulating a stochastic differential equation (SDE) with learned drift \citep{song2021score}.
In this section, $\mathbf{Z}$ is a generic diffusion variable; from \Cref{sec:em-destarring-methodology} on, it is the latent background.

\paragraph*{Forward Process}
The forward diffusion process gradually adds noise to the data until it approximately follows a known noise distribution. Let $\{\mathbf Z_t\}_{t\in[0,1]}$ solve the SDE
\begin{equation}
   \mathrm d\mathbf Z_t = -\frac{1}{2} \beta(t)\mathbf{Z}_t\,\mathrm dt + \sqrt{\beta(t)}\,\mathrm d\mathbf B_t,\quad \mathbf Z_0\sim p_\text{data},
   \label{eq:sde_vp}
\end{equation}
where $\mathbf B_t$ is a standard Brownian motion and $\beta(t)\geq 0$ is the (integrable) noise schedule of a variance-preserving SDE (VP-SDE) \citep{song2021score}.
As the accumulated noise intensity grows with $t$, the contribution of the initial datum $\mathbf Z_0$ decays exponentially in that intensity, and the covariance approaches the identity.
%We select a linear schedule $\beta(t)=\beta_{\min}+t(\beta_{\max}-\beta_{\min})$ such that $\beta_{\min}>0$ and $\beta_{\max}>\beta_{\min}$, the continuous counterpart to the discrete schedule in \cite{ho2020denoising}.

\paragraph*{Reverse Process} Reversing the forward diffusion lets us generate samples from the initial data distribution, starting from its terminal distribution at $t=1$. As \citet{anderson1982reverse} shows, the time reversal of a diffusion process is itself a diffusion under suitable regularity conditions. For the VP-SDE, the reverse-time dynamics are given by
\begin{equation}
    \mathrm d\mathbf Z_t
    =
    \left[
        -\frac12\beta(t)\mathbf Z_t
        -\beta(t)\nabla_{\mathbf z_t}\log p_t(\mathbf Z_t)
    \right]\mathrm dt
    +
    \sqrt{\beta(t)}\,\mathrm d\overline{\mathbf B}_t,
    \label{eq:reverse_sde}
\end{equation}
where time runs backward from $t=1$ to $t=0$, $\overline{\mathbf B}_t$ denotes Brownian motion in reverse time, and $p_t$ is the marginal density of the forward process at time $t$. The forward drift and diffusion coefficients are known, leaving the marginal score $\nabla_{\mathbf z_t}\log p_t(\mathbf Z_t)$ as the only unknown term in the reverse dynamics. This score is estimated from data, and the resulting approximation is used to simulate the reverse process.

\paragraph*{Score Estimation}
The time-dependent marginal score can be estimated by denoising score matching \citep{song2021score}. Although the marginal densities $p_t(\mathbf z_t)$ are generally intractable, the conditional perturbation densities $p_t(\mathbf z_t\mid\mathbf z_0)$ are known analytically. The score is approximated by a neural network $\mathbf s_\theta(\mathbf z_t,t)$ trained to minimize
\begin{equation}
    \mathcal L_{\mathrm{DSM}}(\theta)
    =
    \E_{\mathbf Z_0, t,\mathbf Z_t}
    \left[
        \lambda(t)
        \left\|
            \mathbf s_\theta(\mathbf Z_t,t)
            -
            \nabla_{\mathbf z_t}
            \log p_t(\mathbf Z_t\mid\mathbf Z_0)
        \right\|_2^2
    \right],
    \label{eq:dsm_loss}
\end{equation}
where $t$ is sampled from $(0,1]$, $\mathbf Z_0\sim p_{\mathrm{data}}$, $\mathbf Z_t\sim p_t(\cdot\mid\mathbf Z_0)$, and $\lambda(t)>0$ is a weighting function.
The unrestricted population objective is minimized by the true marginal score.

\paragraph*{Conditional Diffusion Models} Access to joint data samples $(\mathbf Z_0, \mathbf X)$ enables posterior sampling with the score-based methodology. Following \Cref{eq:reverse_sde}, the posterior score $\nabla_{\mathbf z_t}\log p_t(\mathbf Z_t \mid \mathbf{X})$ is estimated so that posterior samples can be drawn by integrating the reverse SDE. \citet{batzolis2021conditional} show that the conditional denoising score-matching objective
\begin{equation}
    \mathcal L_{\mathrm{CDSM}}(\theta)
    =
    \E_{(\mathbf Z_0, \mathbf X), t,\mathbf Z_t}
    \left[
        \lambda(t)
        \left\|
            \mathbf s_\theta(\mathbf Z_t, \mathbf X, t)
            -
            \nabla_{\mathbf z_t}
            \log p_t(\mathbf Z_t\mid\mathbf Z_0)
        \right\|_2^2
    \right]
    \label{eq:dsm_cond_loss}
\end{equation}
is minimized by the posterior score function if the network is sufficiently expressive.

\subsection{Simulation-Based Inference with Diffusion Models}
\label{subsec:sbi}
Simulation-based inference (SBI) uses samples from a simulator to perform inference in scenarios where evaluating the true likelihood function is intractable or impossible \citep{cranmer2020frontier, deistler2025simulation}. A prominent SBI method is neural posterior estimation (NPE), which trains a conditional generative model on simulated parameter--observation pairs to directly approximate the target posterior distribution. By treating the generative architecture as a surrogate, NPE effectively bypasses the need for explicit likelihood evaluations.

Recently, conditional score-based diffusion models have emerged as an expressive class of posterior approximations for use with NPE \citep{geffner2023compositional, sharrock2024sequential, arruda2025diffusion}. Rather than parameterizing the posterior density explicitly, these models learn the scores of Gaussian-perturbed distributions across varying noise scales via conditional score matching (\Cref{subsec:diffusion_models}).
%This score-based approach has been successfully adapted to handle structured SBI settings, including posterior sampling with multiple observations \citep{geffner2023compositional} and extensions to sequential experimental design \citep{sharrock2024sequential}.
In this framework, conditional diffusion training serves as a surrogate objective for posterior estimation. The denoising objective is evaluated entirely using data pairs and Gaussian noise, bypassing evaluation of the simulator's likelihood or the true posterior density. Furthermore, under specific weighting schemes, score-matching objectives upper-bound the forward Kullback--Leibler (KL) divergence between the target distribution and the distribution induced by the learned reverse diffusion process, thus enabling approximate maximum-likelihood estimation \citep{song2021maximum, huang2021variational}. While our implementation optimizes an unweighted $v$-prediction loss \citep{salimans2022progressive} under a cosine noise schedule \citep{nichol2021improved} rather than a likelihood-weighted objective, both formulations share the same minimizer.

\subsection{Expectation--Maximization}
\label{subsec:em}
The EM algorithm is widely used for maximum-likelihood estimation in latent-variable models \citep{dempster1977maximum}. EM alternates between two steps: in the E-step, it computes the posterior distribution of the latent variables given the observed data and the current parameters; in the M-step, it updates the parameters by maximizing the complete-data log-likelihood averaged over this posterior. See \citet{mclachlan2008em} for a comprehensive review.

\subsubsection*{Variational EM}
In many models, the conditional distribution required by the E-step is not available in closed form. Variational EM replaces this exact conditional distribution with an approximation chosen from a tractable family \citep{neal1998view}. Let $\pi$ denote the distribution of a latent variable $\mathbf{Z}$, and $P_\pi$ the joint distribution of latent--observation pairs $(\mathbf{Z},\mathbf{X})$. We write $P_\pi(dx)$ for the marginal distribution of $\mathbf{X}$ and $P_\pi(\cdot\mid x)$ for a conditional distribution of $\mathbf{Z}$ given $\mathbf{X}=x$. Given an observation distribution $P_0$, a variational posterior distribution $Q_\psi(\cdot\mid x)$ induces the completed-data distribution
\begin{equation}
Q_\psi(dz,dx)
:=
P_0(dx)Q_\psi(dz\mid x).
\label{eq:completed-data-distribution}
\end{equation}

The variational EM objective can be expressed as the KL divergence between the completed-data and the model joint distributions. By the chain rule for relative entropy,
\begin{equation}
\begin{aligned}
\KL{Q_\psi(dz,dx)}{P_\pi(dz,dx)}
&=
\KL{P_0(dx)}{P_\pi(dx)} \\
&\quad+
\E_{\mathbf{X}\sim P_0}
\left[
\KL{Q_\psi(\cdot\mid \mathbf{X})}{P_\pi(\cdot\mid \mathbf{X})}
\right].
\end{aligned}
\label{eq:variational-entropy-nu-1}
\end{equation}
For fixed $\pi$, the first term is constant in $\psi$, so minimizing \Cref{eq:variational-entropy-nu-1} over the variational family yields the variational E-step: the exact posterior is replaced by its KL projection onto the chosen family. Conversely, fixing $\psi$ and minimizing the same joint divergence over $\pi$ gives the variational M-step. Thus, variational EM can be viewed as an alternating minimization procedure over joint probability distributions. Classical EM is recovered when the variational family contains the exact posterior and each E-step attains it. This formulation allows the M-step to optimize $\pi$ over an infinite-dimensional family of probability distributions, yielding a nonparametric update \citep{laird1978nonparametric, vardi1993from}. Restricting $\pi$ to a finite-dimensional family results in the usual parametric formulation.

\subsubsection*{Wake--Sleep}
The wake--sleep algorithm is an alternative approach to learning an approximate posterior when the usual variational update is difficult to optimize \citep{hinton1995wake}. The variational E-step in \Cref{eq:variational-entropy-nu-1} minimizes over $\psi$, with $\pi$ held fixed, a conditional KL averaged over $P_0$. The sleep phase instead reverses the direction of the conditional KL and averages over the model-induced observation distribution $P_\pi$, so that it minimizes over $\psi$ the ``forward KL'':
\begin{equation}
\E_{\mathbf{X}\sim P_\pi}
\left[
\KL{P_\pi(\cdot\mid \mathbf{X})}{Q_\psi(\cdot\mid \mathbf{X})}
\right].
\label{eq:sleep-inclusive-kl}
\end{equation}
A draw $(\mathbf{Z}, \mathbf{X})$ from the model joint distribution $P_\pi$ provides paired latent and observed variables that are distributed according to the conditionals in \Cref{eq:sleep-inclusive-kl}. The sleep update can therefore be approximated using complete samples generated from the current model, without requiring evaluation of, or direct sampling from, the posterior of the latent variables.

\section{Methodology}
\label{sec:em-destarring-methodology}
We present the methodology in three parts. First, we formalize an additive image-formation model comprising a fixed foreground simulator and a probability distribution over latent backgrounds. Second, we describe a simulation-based iterative procedure for inferring the background. Third, we analyze the update rules and show that, under certain conditions, they correspond to those of the EM algorithm.
% A realistic physical model of astronomical images of the Galactic plane comprises many interrelated components interacting in complex ways. This often lacks closed-form analytical likelihoods, making direct application of the standard EM framework infeasible. Simulation offers a likelihood-free approach that can capture the nonlinear, non-differentiable interactions across the entire image-processing pipeline, from detection to the final science image, within a computer program.

\subsection{Generative Model}
\label{subsec:generative-model}
An observed image $\mathbf{X} \in \mathbb{R}^{H \times W}$ is formed by the superposition of a latent background $\mathbf{Z} \in \mathbb{R}^{H \times W}$ and a stellar foreground component $\mathbf{S} \in \mathbb{R}^{H \times W}$:
\begin{equation}
   \mathbf{X} = \mathbf{Z} + \mathbf{S}.
\label{eq:photometric-model}
\end{equation}
Additivity models the physical process in which photons reaching the detector originate from both foreground and background sources. We posit a probability distribution $\pi$ for latent backgrounds and assume a fixed foreground simulator, the conditional distribution $P(dx\mid z)$ of the image given the background $z$. The simulator may be seen as a program that injects sources into backgrounds.

Denote the joint distribution of a latent background and an observed image $(\mathbf{Z},\mathbf{X})$ as
\[
P_\pi(d z,d x):=\pi(d z)P(d x\mid z),
\]
and the image distribution induced by $\pi$ and the simulator as its marginal:
\[
P_\pi(d x):=\int P(d x\mid z)\pi(d z).
\]
Let $P_\pi(\cdot\mid x)$ denote a conditional distribution of $\mathbf{Z}$ given $\mathbf{X}=x$ under $P_\pi(d z,d x)$, that is, the Bayes posterior over backgrounds induced by the background distribution $\pi$ and the fixed foreground simulator $P(\cdot \mid z)$.
Observed images are distributed according to $P_0$. Let \[\pi^\star:=\argmin_\pi \KL{P_0(dx)}{P_\pi(dx)}\] denote the population background distribution. When the foreground simulator is correct, $\pi^\star$ is the true background distribution and $P_0(dx)=P_{\pi^\star}(dx)$.
When the background and foreground are mutually independent, the background distribution is identifiable whenever the foreground distribution is fully specified, as shown in Appendix~A.

\subsection{Inference}
\label{subsec:inference}
Given a dataset consisting of independently observed images $\mathbf{X}_1,\ldots,\mathbf{X}_n$ drawn from $P_0$, we seek to learn the posterior distribution $P_{\pi^\star}(\cdot\mid x)$ over latent backgrounds for an arbitrary image $x$ sampled from $P_0$.
We approximate the posterior with $Q_\psi$, learned by iterating with the foreground simulator held fixed. In the E-step, we fix $\hat{\pi}^{(k)}$ and approximate the induced posterior with a conditional amortized diffusion model $Q_{\psi^{(k+1)}}$. We use Monte Carlo sampling via simulated pairs $(\mathbf{Z}^{(k)}, \widetilde{\mathbf{X}}^{(k)}) \sim P_{\hat{\pi}^{(k)}}$ and the conditional amortized diffusion objective in \Cref{eq:dsm_cond_loss} to set
\begin{equation}
\psi^{(k+1)} \in
\argmin_{\psi}
\;
\E_{\mathbf{X}\sim P_{\hat{\pi}^{(k)}}}
\!\left[
\KL{P_{\hat{\pi}^{(k)}}(\cdot \mid \mathbf{X})}{Q_\psi(\cdot\mid \mathbf{X})}
\right].
\label{eq:destarrer_projection}
\end{equation}
Then, in the M-step, with $Q_{\psi^{(k+1)}}$ fixed, we update the background distribution by the Monte Carlo approximation given by the mixture of the estimated conditionals:
\begin{equation}
 \hat{\pi}^{(k+1)}
 :=
 \frac{1}{n} \sum_{j=1}^n Q_{\psi^{(k+1)}}(\cdot \mid \mathbf{X}_j).
 \label{eq:emp-pi-update}
 \end{equation}
Sampling from $\hat{\pi}^{(k+1)}$ amounts to drawing an observed image $\mathbf{X}_j$ uniformly from the data and then sampling $\mathbf{Z}\sim Q_{\psi^{(k+1)}}(\cdot\mid \mathbf{X}_j)$. We summarize the proposed method in \Cref{alg:destarring}.

\begin{algorithm}[t]
\caption{Simulation-Based EM for Background Estimation}
\label{alg:destarring}
\begin{algorithmic}[1]
\REQUIRE Image dataset $\{\mathbf{X}_j\}_{j=1}^{n}$, initial $\hat{\pi}^{(0)}$, simulator $P(\cdot \mid z)$, and number of simulated pairs $m$.

\FOR{$k=0,1,\dots,K-1$}
    \STATE Sample backgrounds $\mathbf{Z}_i^{(k)} \sim \hat{\pi}^{(k)}$ and images $\widetilde{\mathbf{X}}_i^{(k)} \sim P(\cdot \mid \mathbf{Z}_i^{(k)})$ for $i=1,\ldots,m$.
    \STATE Update posterior $Q_{\psi^{(k+1)}}$ by solving \Cref{eq:destarrer_projection}
    using $\{(\mathbf{Z}_i^{(k)},\widetilde{\mathbf{X}}_i^{(k)})\}_{i=1}^{m}$.
    \STATE Update $\hat{\pi}^{(k+1)}$ via \Cref{eq:emp-pi-update}.
\ENDFOR

\RETURN $(Q_{\psi^{(K)}},\hat{\pi}^{(K)})$
\end{algorithmic}
\end{algorithm}

\subsection{Analyzing the Updates}
\label{subsec:analysis}

The proposed algorithm can be understood as a simulation-based EM-like scheme, which reduces to exact EM if the posterior is recovered exactly.
For a candidate background distribution $\pi$, the model joint $P_\pi(dz,dx)$ has image marginal $P_\pi(dx)$ and posterior $P_\pi(\cdot\mid x)$, while the completed-data distribution $Q_\psi(dz,dx)$ pairs the population image distribution $P_0$ with the variational conditional $Q_\psi(\cdot\mid x)$ over backgrounds. The algorithm alternates between updates of $\psi$ and $\pi$.

\paragraph*{E-step}
At iteration $k$, the E-step holds $\pi^{(k)}$ fixed and minimizes over $\psi$ the joint divergence
\begin{equation}
\begin{aligned}
\KL{Q_{\psi}(dz,dx)}{P_{\pi^{(k)}}(dz,dx)}
&=
\KL{P_0(dx)}{P_{\pi^{(k)}}(dx)} \\
&\quad+
\E_{\mathbf{X}\sim P_0}
\left[
\KL{Q_\psi(\cdot \mid \mathbf{X})}{P_{\pi^{(k)}}(\cdot \mid \mathbf{X})}
\right].
\end{aligned}
\label{eq:variational-entropy-nu}
\end{equation}
The first term on the right does not depend on $\psi$, so minimizing over $\psi$ reduces to minimizing the expected conditional divergence. Its minimizer $Q_{\psi^{(k+1)}}$ is the variational approximation to the posterior $P_{\pi^{(k)}}(\cdot\mid x)$. However, direct optimization of the variational objective in \Cref{eq:variational-entropy-nu} is infeasible because the simulator is accessed only as a black box; although samples can be drawn from $P(\cdot\mid z)$, its likelihood cannot be evaluated, and consequently neither can the induced posterior $P_{\pi^{(k)}}(\cdot\mid x)$.

We therefore reverse the conditional KL direction, as in the sleep phase of the wake--sleep algorithm (\Cref{eq:sleep-inclusive-kl}), and train the posterior under the model-induced image distribution $P_{\pi^{(k)}}(dx)$, which admits simulation-based Monte Carlo estimation. At iteration $k$, we draw
\[
    (\mathbf{Z}^{(k)},\widetilde{\mathbf{X}}^{(k)})\sim P_{\pi^{(k)}},
\]
and train a conditional diffusion model on these simulated pairs. This yields an amortized, simulation-based approximation to the sleep update using conditional diffusion training as a surrogate for the sleep objective.
The reversed step reproduces the exact E-step under two conditions. The first is absolute continuity, $P_0(dx) \ll P_{\pi^{(k)}}(dx)$: every set of images with positive probability in the population distribution $P_0$ has positive probability under the model-induced image distribution $P_{\pi^{(k)}}(dx)$. The second is realizability, meaning that the exact posterior lies in the conditional diffusion model class and that training the denoising surrogate attains a global minimizer of the sleep objective, the expected forward KL divergence of \Cref{eq:sleep-inclusive-kl} under $P_{\pi^{(k)}}(dx)$; realizability makes this minimum zero. \Cref{prop:exact-sleep-estep} shows that absolute continuity and a vanishing sleep objective are sufficient for exact E-step realization during the sleep phase.

\begin{proposition}[Exactness of the sleep E-step]
\label{prop:exact-sleep-estep}
Suppose $P_0(dx) \ll P_{\pi^{(k)}}(dx)$. Then,
\[
\E_{\mathbf{X}\sim P_{\pi^{(k)}}}
\left[
\KL{P_{\pi^{(k)}}(\cdot\mid \mathbf{X})}{Q_{\psi^{(k+1)}}(\cdot\mid \mathbf{X})}
\right]
=0
\]
implies that
\[
\E_{\mathbf{X}\sim P_0}
\left[
\KL{Q_{\psi^{(k+1)}}(\cdot\mid \mathbf{X})}{P_{\pi^{(k)}}(\cdot\mid \mathbf{X})}
\right]
=0.
\]
\end{proposition}
A proof of \Cref{prop:exact-sleep-estep} appears in Appendix~B. When this E-step is combined with an exact M-step, the complete iteration inherits EM's monotone descent in the joint KL objective of \Cref{eq:variational-entropy-nu-1}. In practice, the assumptions typically do not hold exactly: finite network capacity, imperfect optimization, and the use of a surrogate loss leave the sleep objective above zero.

\paragraph*{M-step}
Holding $Q_{\psi^{(k+1)}}$ constant, we update the background distribution using the latent-background marginal of the joint distribution that pairs each observed image $x\sim P_0$ with a draw from $Q_{\psi^{(k+1)}}(\cdot\mid x)$. The chain rule for relative entropy in the latent direction gives
\begin{equation}
\KL{Q_{\psi^{(k+1)}}(dz,dx)}{P_\pi(dz,dx)}
=
\KL{Q_{\psi^{(k+1)}}(dz)}{\pi(dz)}
+
C,
\label{eq:variational-entropy-pi}
\end{equation}
where $Q_{\psi^{(k+1)}}(dz):=\int Q_{\psi^{(k+1)}}(dz\mid x)P_0(dx)$ and $C$ depends on $\psi^{(k+1)}$ but not on $\pi$.
Hence, the unrestricted M-step updates the background distribution according to
\begin{equation}
\pi^{(k+1)}
=
\int Q_{\psi^{(k+1)}}(\cdot\mid x)\,P_0(dx).
\label{eq:background-update}
\end{equation}
That is, the updated background distribution is the mixture of the posteriors $Q_{\psi^{(k+1)}}(\cdot\mid x)$ over observed images $x\sim P_0$. Because $\pi$ ranges over all background distributions rather than a finite-dimensional family, the M-step is nonparametric: we approximate the mixture empirically using samples.

\section{Simulation Studies}
\label{sec:simulations}

We conduct two simulation studies. The first tests whether the diffusion-based amortized posterior approximation used in the E-step recovers backgrounds drawn from a known distribution. The second runs the full EM loop under controlled misspecification of the initial background distribution and tracks the inferred distribution throughout.

\begin{figure}[t]
    \centering
    \begin{subfigure}[b]{0.31\linewidth}
        \centering
        \includegraphics[width=\linewidth]{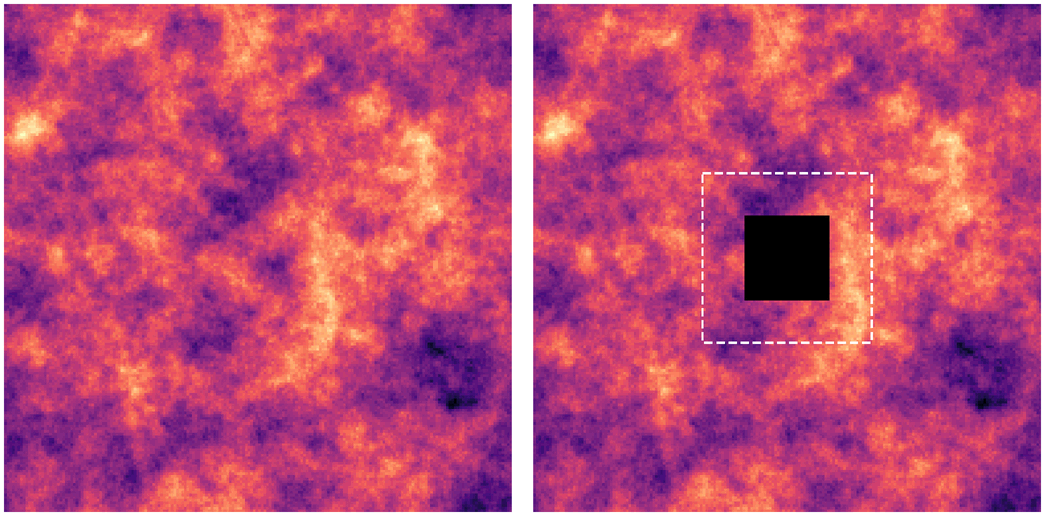}
        \caption{Gaussian random field}
        \label{fig:grf-sbs}
    \end{subfigure}%
    \hspace{0.02\linewidth}
    \begin{subfigure}[b]{0.31\linewidth}
        \centering
        \includegraphics[width=\linewidth]{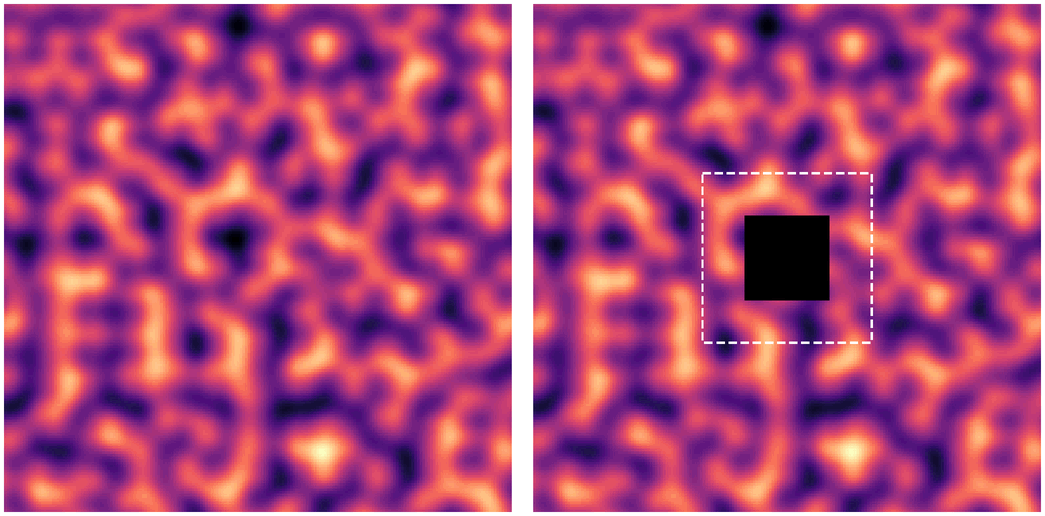}
        \caption{Perlin noise}
        \label{fig:perlin-noise-sbs}
    \end{subfigure}
    \hspace{0.02\linewidth}
    \begin{subfigure}[b]{0.31\linewidth}
        \centering
        \includegraphics[width=\linewidth]{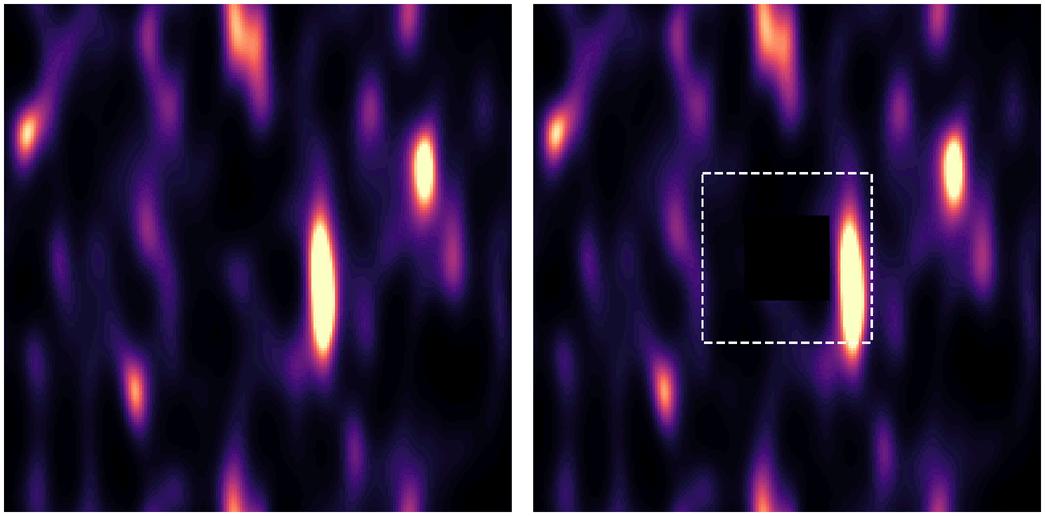}
        \caption{Anisotropic log-GRF}
        \label{fig:log-grf-sbs}
    \end{subfigure}

    \caption{Structured background sample pairs employed for amortized posterior inference over the masked area, conditioned on the visible pixels within the dashed region.}
    \label{fig:masked-sim-samples}
\end{figure}

\subsection{Amortized Posterior Approximation}
\label{subsec:amortized-posteriors}

We compare methods on three classes of structured backgrounds: a Gaussian reference case and two non-Gaussian classes that pose distinct inferential challenges (bimodality; skewness and anisotropy). We chose these classes because the conditional distribution of the masked pixels given the observed neighboring pixels is either known exactly or computationally feasible to evaluate. Gaussian random fields (GRFs) serve as the reference case, providing an analytically tractable conditional distribution and broad spatial correlations that resemble those observed in astronomical backgrounds (\Cref{fig:grf-sbs}). Perlin noise produces spatially coherent, non-Gaussian patterns through interpolation between random gradient vectors and is a standard procedural model in computer graphics \citep{perlin1985image} (\Cref{fig:perlin-noise-sbs}). For Perlin noise, posterior marginals over individual pixels are typically bimodal, making this a stress test for multimodal posterior approximation.
Finally, the log-Gaussian random field (\Cref{fig:log-grf-sbs}) exhibits right-skewed marginal distributions with strictly positive support \citep{lee1997estimation} and values spanning several orders of magnitude \citep{oppermann2013reconstruction}; we use an anisotropic kernel to generate filamentary structures. Details of each process may be found in Appendix~C.

\paragraph*{Compared Methods} We compare three approaches to background modeling: diffusion models, variational autoencoders (VAEs) \citep{kingma2013auto}, and local pixel-wise infilling (LPI) \citep{saydjari2022photometry}. Diffusion models and VAEs are both neural inference methods, and we compare their posterior calibration. In contrast, LPI is a masked background inpainting method that estimates a local covariance matrix for each source and samples from the posterior over hidden pixels under the assumption of joint Gaussianity. Recent surveys use LPI for background modeling \citep{saydjari2023dark}, and it serves as a strong baseline. Details about network training appear in Appendix~D.

\begin{figure}[t]
    \centering
 \includegraphics[width=\linewidth]{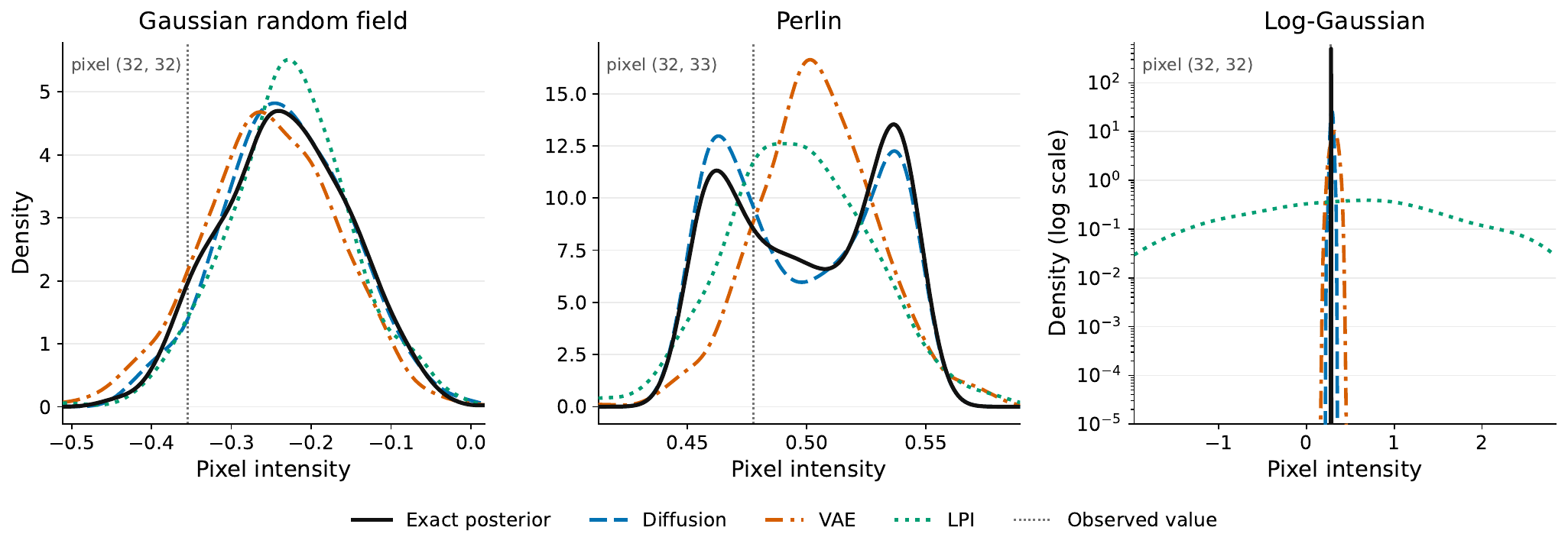}
    \caption{Posterior distributions for a fixed pixel located in the first quadrant of the masked areas shown in \Cref{fig:masked-sim-samples}. The diffusion model estimates the pixel posterior marginals better than both the VAE and LPI on Perlin and log-Gaussian fields.}
    \label{fig:perlin-gp-kde}
\end{figure}

\paragraph*{Posterior Calibration Evaluation} Since pixels are the basic unit of measurement in photometry, we assess posterior calibration using pixel-wise marginals. For a single background realization, as shown in \Cref{fig:masked-sim-samples}, the masked region defines a posterior distribution, and we can examine the resulting marginals for selected pixels (\Cref{fig:perlin-gp-kde}). To evaluate posterior quality over many different conditioning backgrounds, however, we rely on variational simulation-based calibration (VSBC) \citep{talts2018validating, yao2018yes}. Intuitively, if a univariate posterior is calibrated, the posterior quantile of the true pixel value is approximately uniformly distributed across simulated backgrounds. We compute these quantiles either at specific representative pixels (one in each quadrant plus one at the center) or at randomly chosen pixels within the masked region; the latter approach yields a succinct, image-level diagnostic.
Appendix~B.1 provides more detail on the diagnostic procedure and its amortized random-pixel extension (AVSBC).
\begin{table}[b]
\centering
\caption{Energy and variogram scores on held-out simulations (scaled for readability). Values are means over 10 reruns, each using 250 held-out fields (2,500 total per background and method); uncertainty is the rerun standard deviation. Lower is better; bold indicates the best approximate method.}
\label{tab:simulation-posterior-diagnostics}
{\small
\setlength{\tabcolsep}{4pt}
\begin{tabular}{llcc}
\toprule
Background & Method
& Energy score ($\times 100$)
& Variogram score ($\times 1{,}000$) \\
\midrule
Gaussian random field
& Prior  & $63.658 \pm 1.845$ & $66.4063 \pm 0.6761$ \\
& Exact posterior  & $24.546 \pm 0.197$ & $49.5287 \pm 0.3653$ \\
& Diffusion        & $\mathbf{24.945 \pm 0.166}$ & $\mathbf{50.1730 \pm 0.3378}$ \\
& VAE              & $25.068 \pm 0.295$ & $54.9268 \pm 0.4183$ \\
& LPI              & $25.947 \pm 0.254$ & $57.2061 \pm 0.3656$ \\
\cmidrule(lr){1-4}
Perlin noise
& Prior  & $69.156 \pm 0.582$ & $101.4010 \pm 0.7073$ \\
& Exact posterior  & $31.761 \pm 0.292$ & $55.0988 \pm 0.5540$ \\
& Diffusion        & $\mathbf{31.932 \pm 0.172}$ & $\mathbf{55.3837 \pm 0.4005}$ \\
& VAE              & $34.646 \pm 0.276$ & $60.9132 \pm 0.6387$ \\
& LPI              & $33.063 \pm 0.223$ & $62.9401 \pm 0.5424$ \\
\cmidrule(lr){1-4}
Log-Gaussian random field
& Prior  & $56.635 \pm 3.418$ & $126.1095 \pm 9.2423$ \\
& Exact posterior  & $0.100 \pm 0.005$  & $0.0042 \pm 0.0003$ \\
& Diffusion        & $\mathbf{1.417 \pm 0.103}$  & $\mathbf{0.3708 \pm 0.0275}$ \\
& VAE              & $9.255 \pm 1.673$  & $15.4308 \pm 8.4919$ \\
& LPI              & $16.455 \pm 1.548$ & $64.0377 \pm 2.5309$ \\
\bottomrule
\end{tabular}
}
\end{table}

\paragraph*{Results} On Perlin noise and log-Gaussian backgrounds, diffusion-based posterior approximations more faithfully capture the target pixel-wise posteriors, producing quantile distributions closer to uniform, whereas the other methods deviate markedly (Appendix~E.1). On GRFs, all three methods are close to uniform. Under the interpretation of deviations from uniformity in \citet{talts2018validating}, LPI is overdispersed, while the VAE is underdispersed on Perlin noise but overdispersed on the log-Gaussian random field. These results support the use of diffusion models as amortized posterior approximations for structured background inference. \Cref{tab:simulation-posterior-diagnostics} reports two joint predictive diagnostics, both proper scoring rules: the energy score \citep{gneiting2007strictly}, a multivariate generalization of the continuous ranked probability score, and the variogram score \citep{scheuerer2015variogram}, which compares predicted and observed differences between pairs of pixels and is sensitive to errors in spatial dependence. Diffusion models outperform the VAE and LPI for every background class.

\subsection{Simulation-Based EM}
\label{subsec:simulated-em}

Next, we study \Cref{alg:destarring} in a controlled setting where the background-generating distribution is known and the foreground simulator is fixed, to test whether it can recover the background distribution from a misspecified initialization.

\paragraph*{Convergence Under Controlled Misspecification} In each experiment, we select a ground-truth background family (GRF, Perlin noise, log-Gaussian random field, or a heavy-tailed Student-$t$ process, all constructed in Appendix~C) and rescale it to have mean 400, matching realistic DECaPS background levels. We then add Gaussian detector read noise with standard deviation $\sigma=20$ and inject a single real DECaPS star. The resulting images form the observed data. The EM loop is initialized from a misspecified background distribution that may be incorrect at both the family and mean levels.
At each iteration, we train a conditional diffusion model $Q_{\psi^{(k+1)}}$ on simulated pairs $(\mathbf{Z}^{(k)}, \widetilde{\mathbf{X}}^{(k)})$ of a candidate background and its simulated image (E-step), and update the background estimate according to \Cref{eq:emp-pi-update} (M-step). The M-step samples backgrounds from $Q_{\psi^{(k+1)}}$ conditioned on each observed image and pools them into the empirical background estimate; \Cref{fig:sim-sample-evol} shows how this estimate evolves across iterations for one observation. See Appendix~D for further details.

\begin{figure}[t]
    \centering
    \includegraphics[width=\linewidth]{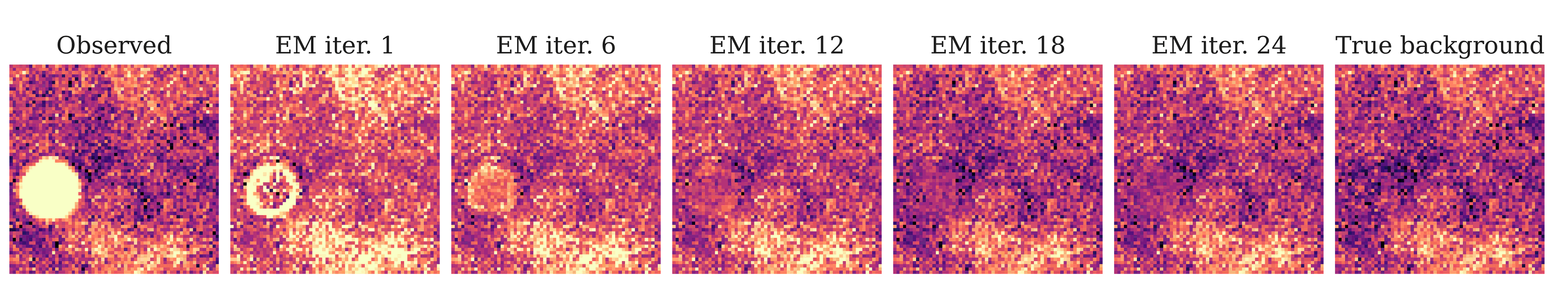}
    \caption{Background estimates across EM iterations for one simulated observation: a ground-truth background plus a star taken from DECaPS data. Artifacts and intensity offsets from the misspecified initialization recede over the iterations.}
    \label{fig:sim-sample-evol}
\end{figure}

\begin{figure}[b]
    \centering
    \includegraphics[width=\linewidth]{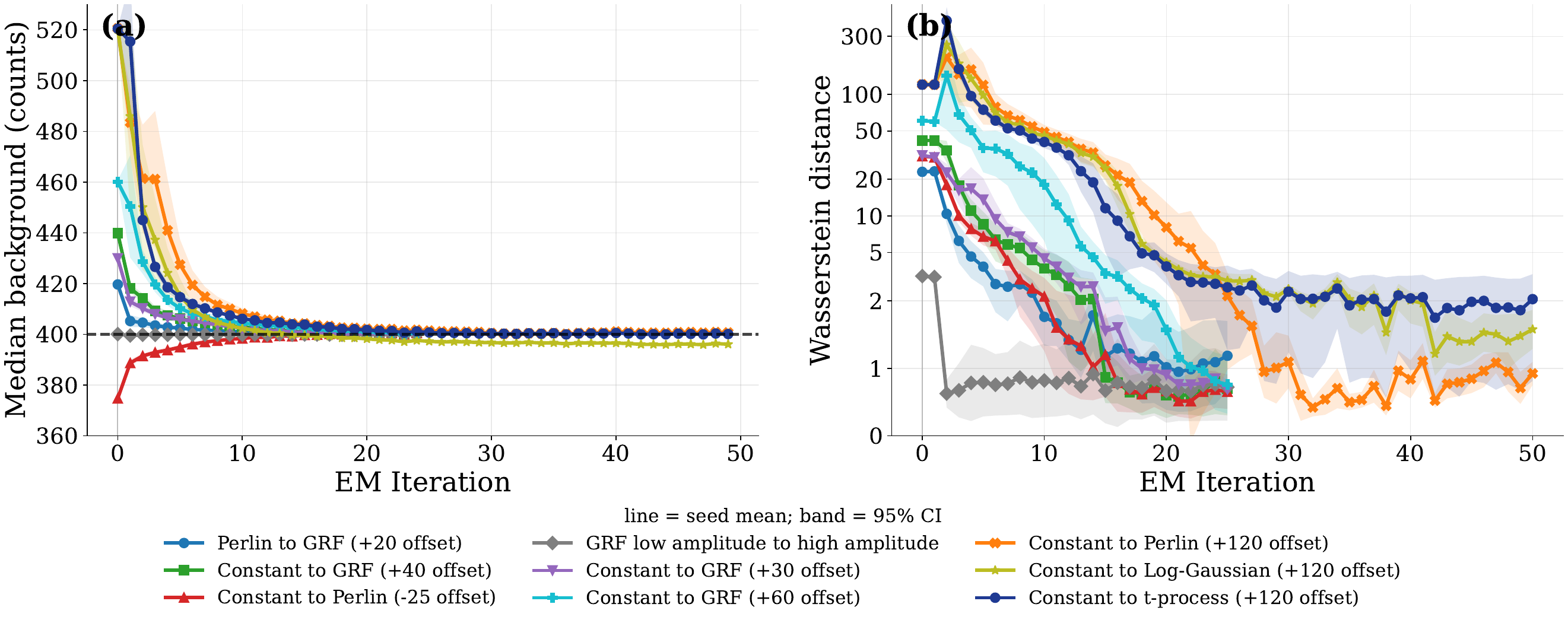}
    \caption{EM-loop convergence under controlled misspecification: median background level (left; dashed = ground truth) and Wasserstein distance to the ground-truth distribution (right). Lines are means over five seeds; bands are 95\% intervals. Despite initial misspecification, the inferred background converges to the ground truth.
    }
    \label{fig:synthetic-destarrer-em-convergence}
\end{figure}

\Cref{fig:synthetic-destarrer-em-convergence} summarizes the behavior across experiments. In each setting, the algorithm progressively corrects the initial misspecification, with the inferred background distribution moving toward the ground truth over successive iterations. These results suggest that \Cref{alg:destarring} converges under the tested background misspecifications, provided the foreground simulator is known. We run each experiment five times with different seeds to check whether the results are sensitive to the particular random draws.

\paragraph*{Flux Recovery and Structure Preservation} Within this second study, we also evaluate the proposed method on photometric benchmarks. Because improved background estimates enhance both flux estimation and structure preservation, we monitor star flux recovery and power-spectrum slope reconstruction across EM iterations. To assess flux recovery, we inject a star of known flux into a clean background, subtract our posterior background estimate, and measure the recovered flux via aperture photometry (summing the flux within a fixed radius of the star); bias is defined as the recovered flux error relative to the true injected flux. Evaluating power-spectrum slopes is more involved: we compute the power spectrum of the posterior background estimates, average it azimuthally (over annuli of constant radial frequency; Appendix~F.3), and measure the resulting slope on a log--log scale.

For this evaluation, we use a ground-truth distribution composed of a balanced mixture of GRFs with known power-spectrum slopes (Appendix~D). We vary the slope $\gamma$ from $1$ to $4.5$ in $0.5$ increments. As iterations progress, star flux recovery shifts from severe underestimation to negligible flux bias, and the slope-estimation error decreases (Appendix~E.2).

\section{Application to DECaPS}
\label{sec:appl-decaps}

\begin{figure}[b]
  \centering \includegraphics[width=\linewidth]{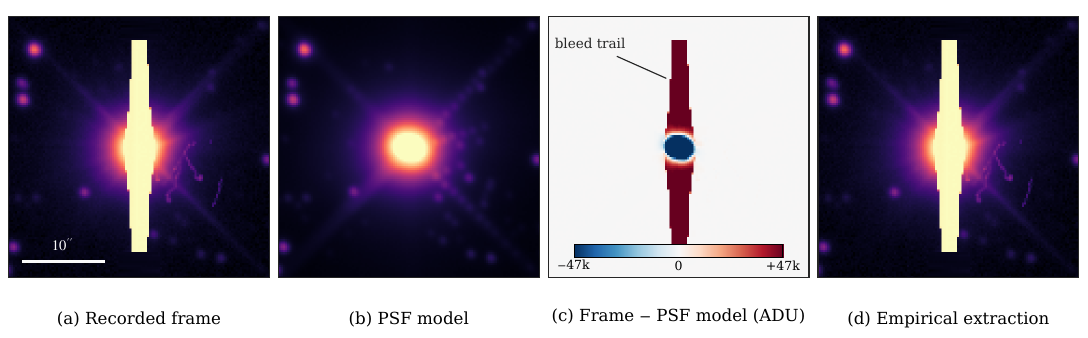}
  \caption{Four panels show the same $121\times121$-pixel cutout around a saturated star, one bright enough to exceed the detector's capacity in its central pixels. (a) The recorded frame. (b) The Crowdsource PSF model of the star. (c) The difference shows that the PSF model overestimates the core and underestimates the bleed trails. (d) The empirical foreground contains a saturation plateau (a flat core at the detector's capacity), bleed trails, spikes, and wings.}
  \label{fig:S6}
\end{figure}

\subsection{Data Description}
\begin{figure}[b]
\centering
\includegraphics[width=\linewidth]{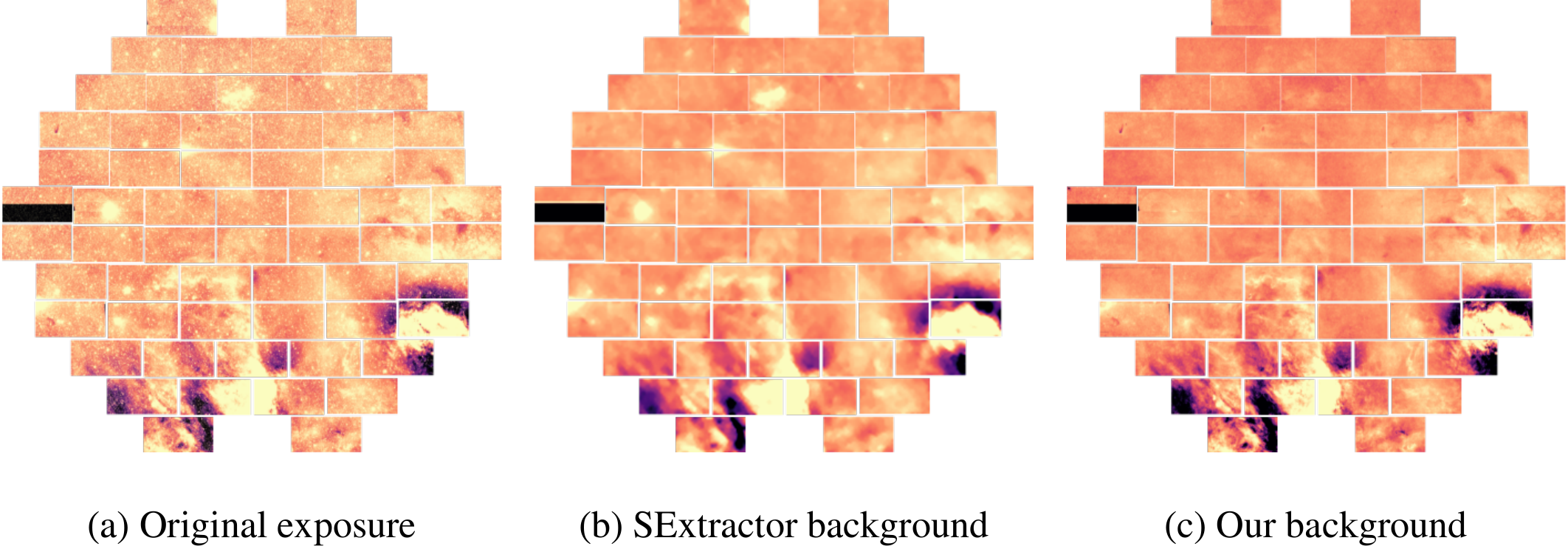}
\caption{Qualitative comparison of background estimates for a DECaPS exposure. (a) Original DECaPS $r$-band mosaic as observed, composed of $60$ CCD frames. (b) SExtractor background estimates for the same exposure. (c) Posterior background estimates for all frames of the same exposure, reconstructed into a mosaic; the estimates are sharper than those in (b), capture higher-frequency structure, and exclude saturated stars.}
\label{fig:injection_results_084305}
\end{figure}

We use a subset of DECaPS in the $r$ band: 98 DECam science exposures, stored as FITS (Flexible Image Transport System) images, from two observing dates, January 19--20, 2017. We obtained these exposures from the NOIRLab Astro Data Archive by querying the instrument-calibrated DECam image products in the $r$ filter. For each exposure, we also retrieved the corresponding Crowdsource \citep{schlafly2018decam, saydjari2023dark} catalog and PSF model product from the DECaPS reduction tree, yielding one-to-one matched image, catalog, and PSF-model files. Each exposure consists of the $60$ operational CCD science images (of the $62$ science CCDs), arranged in a mosaic covering the DECam focal plane (\Cref{fig:injection_results_084305}). We bin each frame $4\times4$, to $1024\times512$ pixels at $1.052''$ per pixel. This yields a total of $5,880(=98\times60)$ CCD frames, each with photometric measurements and PSF information, which we use to train and validate our method on fields in the Galactic plane.

\subsection{Foreground Simulator} Parametric PSF models generally cannot capture instrument-specific artifacts such as bleed trails (charge spilling along CCD columns from saturated pixels), diffraction spikes (streaks caused by the telescope's support structure), and extended wings, thereby propagating errors into background inference (\Cref{fig:S6}). To address these limitations, we implement a semi-synthetic foreground model that bypasses parametric simulations by empirically extracting and sampling foreground realizations directly from data. This empirical approach captures complex, detector-specific contamination signatures using a curated library derived from the same instrument configuration. Similar data-driven simulation methodologies have been used in astronomical image analyses, including strong-lensing searches that superpose simulated signals onto real foreground galaxy cutouts \citep{petrillo2017finding, he2020deep}. We specify the simulator construction in Appendix~D.2.

\begin{figure}[t]
  \centering
  \includegraphics[width=\linewidth]{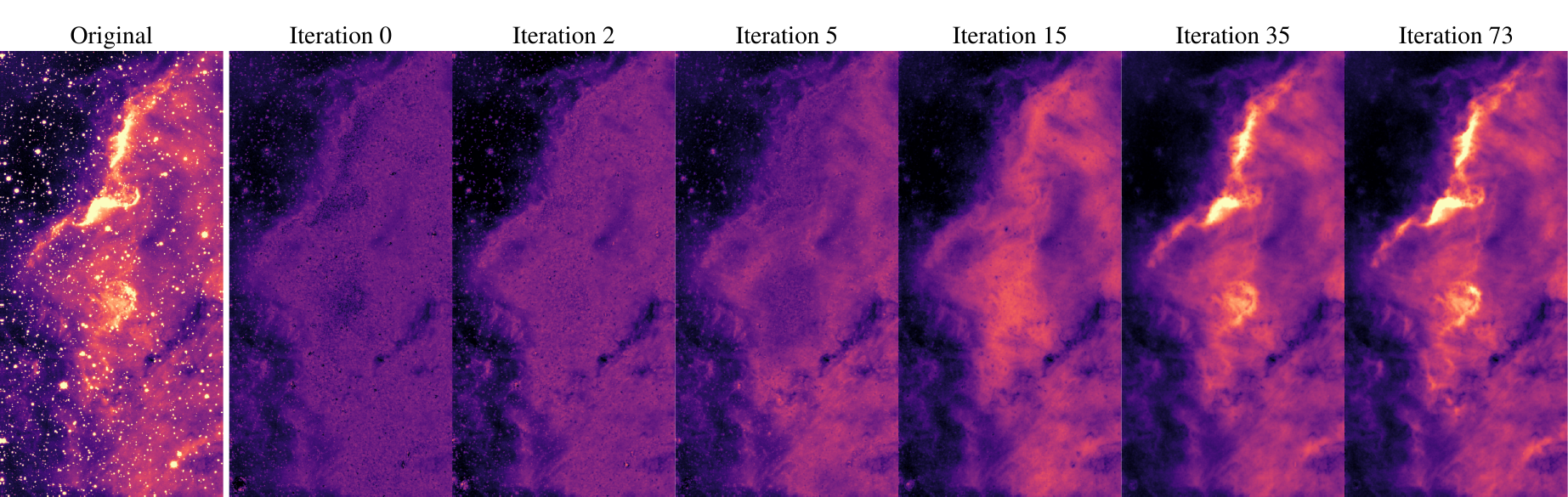}
  \caption{Background estimate progression for a highly structured filamentary background, with the original frame on the left. At each iteration, we fit the amortized posterior in the E-step and then update background estimates during the M-step.
  }
  \label{fig:n14-strip}
\end{figure}

\subsection{Visual Estimates} \Cref{fig:n14-strip} shows how background estimates evolve across EM iterations for a challenging filamentary frame. Each panel is a single posterior draw with $25$ sampling steps. The nebulous filament in the frame lacks a tractable analytical expression. Nevertheless, our final estimate qualitatively reproduces the complex underlying structure. We also produce background estimates for a single exposure and assemble them into a mosaic that displays the exposure's larger-scale structure (shown beside the original exposure in \Cref{fig:injection_results_084305}). Although we apply the amortized posterior to each of these frames independently ($60$ in total), larger-scale structure and mean background level vary smoothly across frames within the exposure. Among the $100$ iterates of the amortized posterior $Q_\psi$, we select the one with the smallest flux-recovery bias in star-injection tests on a subset spanning multiple CCD--exposure combinations. Unlike in \Cref{alg:destarring}, the background pool in each M-step also includes synthetic backgrounds, starting from constant backgrounds perturbed by Gaussian noise, which empirically improves stability across iterations. Implementation details appear in Appendix~D.

\subsection{Star Injection} Astronomical image pipelines typically include a background-removal stage before cataloging, so errors in background estimation can propagate and bias photometric measurements. Thus, more accurate background estimation should yield less-biased flux estimates. We estimate each background from the frame, inject semi-synthetic stars into the
background-subtracted image, and measure how accurately the injected fluxes are
recovered. We compare our background estimates with those of three other estimators: the sky model of Crowdsource \citep{schlafly2018decam}, the background map of SExtractor \citep{bertin1996sextractor}, and a local median filter. Sources are rendered with the pre-calibrated, position-dependent PSF model. We select injection locations only if they are farther than 40 pixels from any cataloged star, reducing possible contamination from nearby sources in the image. To estimate the injected flux, we subtract the estimated background and perform maximum-likelihood PSF photometry under a Gaussian-noise model.

\begin{figure}[t]
\centering
\includegraphics[width=\linewidth]{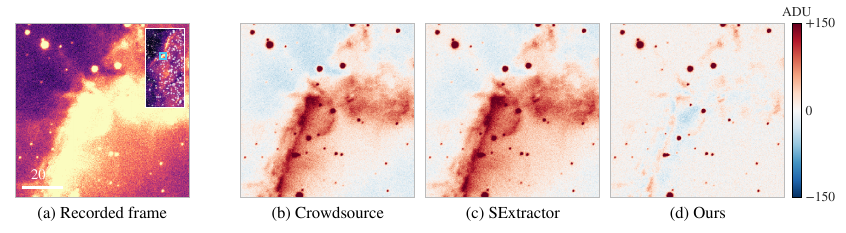}
\caption{Residuals of three estimators for a cutout from \Cref{fig:n14-strip}. (a) $256\times256$ region with the largest variance after source masking; inset: full frame with cutout marked. (b)--(d) Residuals after subtracting each model's background estimate, shown on a common scale. Spatially correlated residuals from background misspecification bias flux estimates.}
\label{fig:n14-injection}
\end{figure}

We hold out the filamentary frame in \Cref{fig:n14-strip} from the subset used for iterate selection. Its highly structured morphology makes it a challenging star-injection benchmark. Our background estimates show little evidence of spatially correlated residual structure compared to other methods (\Cref{fig:n14-injection}), which fail to remove filamentary structure effectively and thus bias flux estimates for nearby stars. The resulting flux-recovery $Z$-scores are centered near zero, although somewhat underdispersed relative to the standard normal. The median fractional flux bias is negative for every injected SNR, so photometry on frames with our background subtracted underestimates stellar flux, though less so than the other background estimators (\Cref{tab:n14_flux_recovery}).

\begin{table}[b]
\centering
\caption{Flux recovery from star-injection statistics on the filamentary frame. We compare four background estimators under identical conditions: the same 181 injection positions at five injected SNR levels, and the same flux estimator. Each background is estimated once, from the original frame. Bias is the median fractional flux error $\hat{f}/f_{\rm true}-1$ $\pm$ the median absolute deviation (MAD). The $Z$-score $(\hat{f}-f_{\rm true})/\sigma_{\hat{f}}$ gives one value per star, so it is aggregated over the 181 positions. Our estimated background gives the smallest flux bias throughout.}
\label{tab:n14_flux_recovery}
\small
\setlength{\tabcolsep}{4pt}
\resizebox{\linewidth}{!}{%
\begin{tabular}{lcccccccc}
\toprule
  & \multicolumn{5}{c}{Flux bias at injected SNR} & \multicolumn{3}{c}{$Z$} \\
\cmidrule(lr){2-6}\cmidrule(lr){7-9}
Background & 3 & 5 & 8 & 12 & 20 & median & robust sd & $|Z|>3$ \\
\midrule
Local median & $-0.716\pm1.660$ & $-0.430\pm0.996$ & $-0.269\pm0.622$ & $-0.179\pm0.415$ & $-0.107\pm0.249$ & $-0.34$ & $1.18$ & 3.3\% \\
Crowdsource  & $-0.964\pm1.590$ & $-0.578\pm0.954$ & $-0.361\pm0.596$ & $-0.241\pm0.398$ & $-0.145\pm0.239$ & $-0.48$ & $1.12$ & 3.9\% \\
SExtractor   & $-1.054\pm1.638$ & $-0.633\pm0.983$ & $-0.395\pm0.614$ & $-0.264\pm0.409$ & $-0.158\pm0.246$ & $-0.49$ & $1.17$ & 3.3\% \\
Ours & $\mathbf{-0.238\pm1.034}$ & $\mathbf{-0.143\pm0.620}$ & $\mathbf{-0.089\pm0.388}$ & $\mathbf{-0.059\pm0.259}$ & $\mathbf{-0.036\pm0.155}$ & $\mathbf{-0.11}$ & $\mathbf{0.73}$ & $\mathbf{2.2}$\% \\
\bottomrule
\end{tabular}}
\end{table}

\subsection{Background Structure Preservation} 
\begin{figure}[t]
  \centering
  \makebox[\linewidth][c]{%
    \begin{minipage}[t]{0.49\linewidth}
      \centering
      \includegraphics[width=\linewidth]%
        {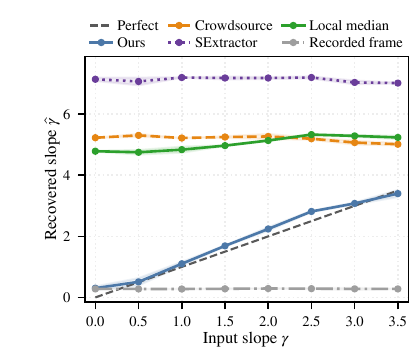}
      \vspace{2pt}
      \parbox{0.98\linewidth}{
        \captionof{figure}{Power-spectrum slope recovery on held-out synthetic backgrounds. Recovered slopes match input $\gamma$ across the tested range.}
        \label{fig:slope-recovery}
      }
    \end{minipage}
    \hspace{0.05\linewidth}
    \begin{minipage}[t]{0.49\linewidth}
      \centering
      \includegraphics[width=\linewidth]%
        {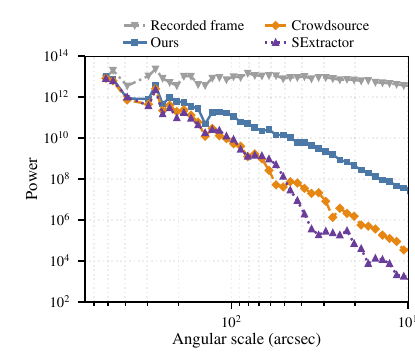}
      \vspace{2pt}
      \parbox{0.98\linewidth}{
        \captionof{figure}{Power spectrum of the filamentary frame. The recovered background follows the expected near-power-law behavior.}
        \label{fig:n14-power-law}
      }
    \end{minipage}%
  }
\end{figure}

Fourier analysis characterizes morphology across multiple scales. Dust emission in the ISM has a power-law power spectrum, $P(k) \propto k^{-\gamma}$, with $k$ the radial spatial frequency \citep{mivilledeschenes2007statistical}. Power-spectrum analysis is widely used in ISM studies, especially for dust-scattered light and for comparing complementary tracers \citep{mivilledeschenes2016probing, liu2025quantitative}. We use the power spectrum as one summary of background structure. To test whether the amortized posterior $Q_\psi$ recovers a known power-spectrum slope, we inject foregrounds into simulated backgrounds with a known slope, estimate the background, and fit its power-spectrum slope. We do not use these synthetic backgrounds for training; they serve as a held-out benchmark for power-spectrum preservation. In \Cref{fig:slope-recovery}, we show the results for power-spectrum slopes ranging from $\gamma=0$ to $\gamma=3.5$ in $0.5$ increments, repeating the estimation process five times for each slope. Among the estimators considered, only our amortized posterior $Q_\psi$ consistently recovers the true power-spectrum slope across the full range of simulated backgrounds, while Crowdsource, a local median filter, and SExtractor all overestimate the slope, recovering values of about 5 to 7 regardless of the input.

\begin{figure}[t]
  \centering
  \includegraphics[width=\linewidth]{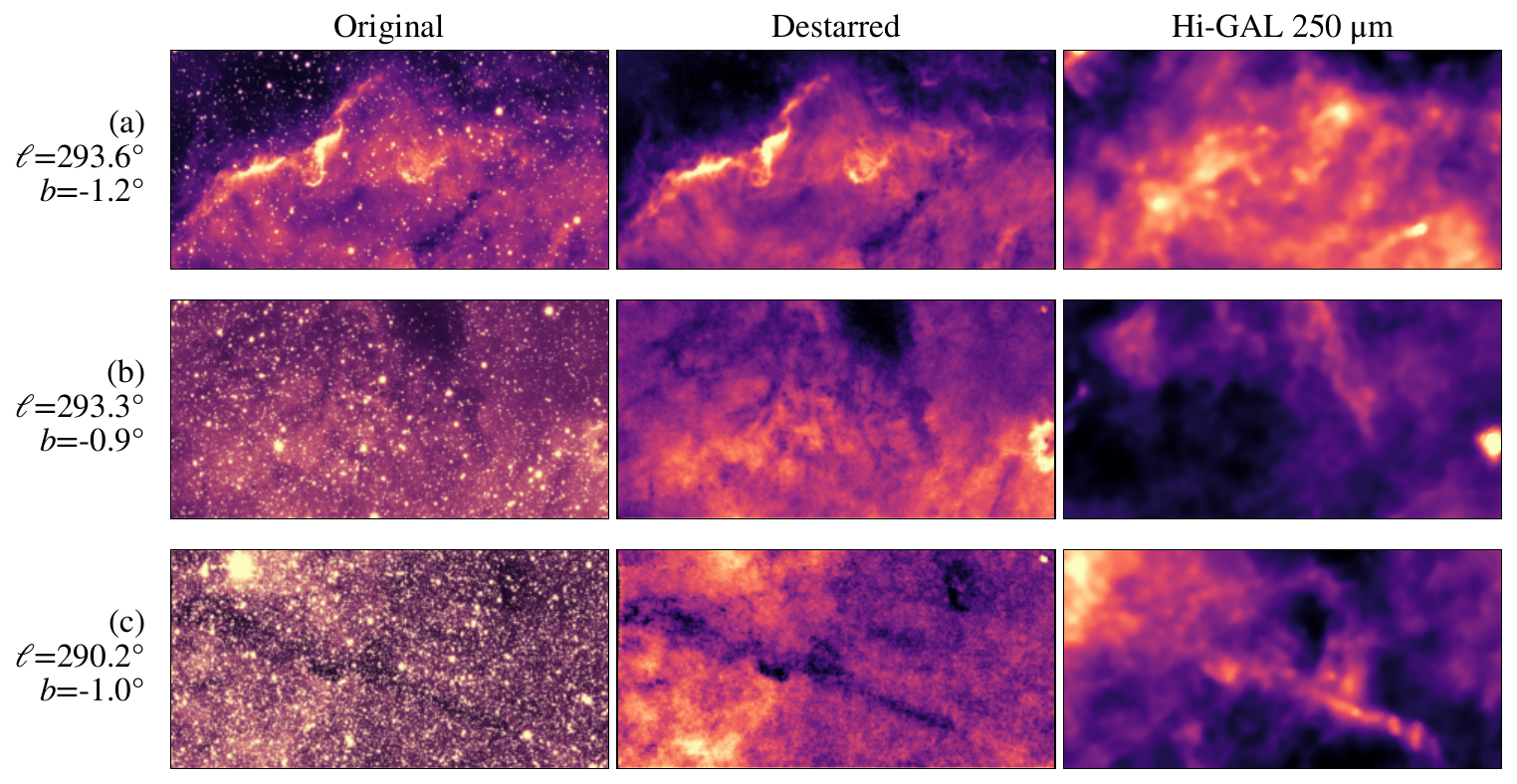}
  \caption{Three fields of increasing source density (rows) compared with background estimates and Hi-GAL data (columns): (a) a structured background showing weak correlation with Hi-GAL dust; (b) a diffuse background with morphology anticorrelated with dust structure (light behind the dust); (c) a heavily crowded field whose background estimate reveals large-scale variations and a prominent dust lane in anti-phase with the far-infrared map.}
  \label{fig:herschel-selection}
\end{figure}

Structure over a broad range of spatial scales is visible in the filamentary frame in \Cref{fig:n14-strip}, making it a natural candidate for power-spectrum analysis. \Cref{fig:n14-power-law} displays the estimated power spectrum of the filamentary frame at the selected iteration. After background estimation, the spectrum is approximately linear in log--log space over the fitted range, consistent with scale-free behavior. The estimated power-spectrum slope is $\hat{\gamma}=3.08$. This value lies within the broad range of power-spectrum slopes reported for diffuse ISM emission \citep{mivilledeschenes2007statistical}; however, this frame sits on an H\,\textsc{ii} region, a cloud of ionized hydrogen that glows brightly in the H$\alpha$ emission line (field (a) in \Cref{fig:herschel-selection}), so its spectrum likely reflects ionized gas as well as dust. In contrast, Crowdsource and SExtractor produce substantially steeper spectra, indicating a loss of power at high frequencies (i.e., on small scales). Moreover, the power spectrum in the original recorded frame is flattened by the presence of sources. The fitted slope stabilizes over the EM iterations: slope estimates start at $2.60$, reach $3.35$, and stabilize near $3.10$ around the $50$th iteration (Appendix~G).

\subsection{Multi-Wavelength Comparison} To test whether our estimated backgrounds recover genuine diffuse structure, we compare them to an independent tracer of the ISM: \qty{250}{\um} dust continuum emission from Hi-GAL (\Cref{fig:herschel-selection}). We split the relationship between the two maps into the magnitude-squared coherence, $\rho^2(k)$, which measures the strength of association as a function of spatial frequency, and the cross-spectrum phase $\Delta\varphi(k)$, the argument of the azimuthally averaged cross-spectrum, whose cosine distinguishes in-phase ($+1$) from anti-phase ($-1$) structure.
Light scattered by dust should correlate positively with this tracer, whereas background light extinguished by dust should correlate negatively. When dust scattering and extinction do not dominate the diffuse optical background, its correlation with this infrared tracer is expected to be weak. Because DECaPS (optical) and Hi-GAL (far-infrared) probe different physical processes---scattered or extinguished starlight versus thermal dust emission---and share neither calibration nor PSF, any morphological agreement is unlikely to reflect shared instrumental systematics. There is precedent for this comparison: at intermediate Galactic latitudes, the morphology of cirrus (diffuse interstellar dust clouds) in optical images closely matches that in far-infrared maps \citep{liu2025quantitative}, and dust-scattered starlight in a high-latitude cirrus cloud has been studied alongside maps from the Planck and WISE satellites \citep{mivilledeschenes2016probing}. Stars contribute little at \qty{250}{\um}, so Hi-GAL maps need minimal foreground removal and provide an independent reference for diffuse structure.

\begin{figure}[t]
  \centering
  \includegraphics[width=\linewidth]{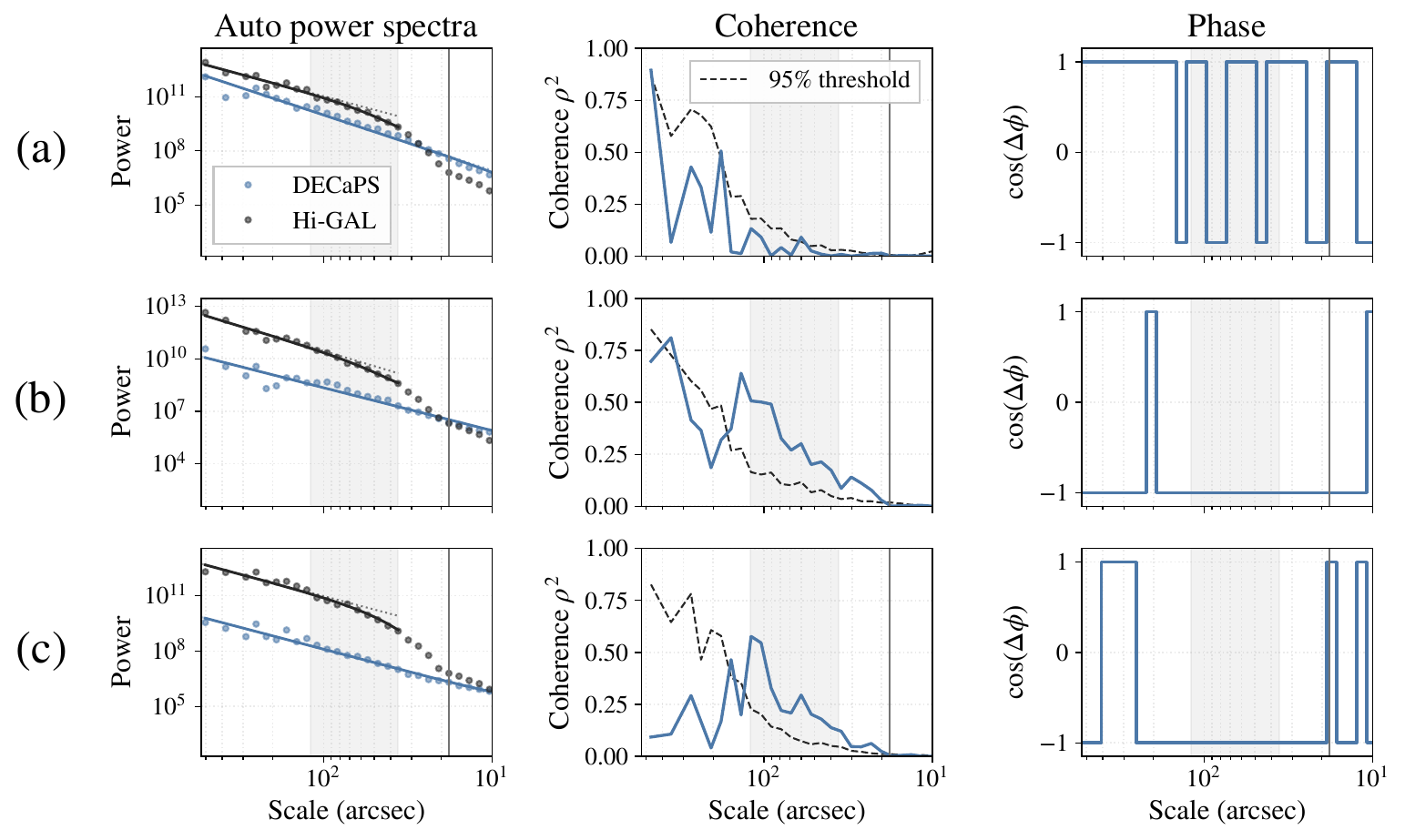}
  \caption{Beam-corrected power spectra, coherence, and cross-spectrum phase between the estimated DECaPS background and Hi-GAL \qty{250}{\um} for panels (a)--(c) in \Cref{fig:herschel-selection}. The shaded band in each column marks the $[36'',120'']$ range used for summary statistics; the vertical line marks Hi-GAL's native $18''$ beam full width at half maximum, below which the comparison is unreliable. (Left) Auto power spectra of the estimated background (blue) and Hi-GAL (black). (Middle) Coherence $\rho^2(k)$ with the 95\% phase-randomized significance threshold. Coherence values above the dashed line are considered significant (Appendix~F.7). (Right) Cross-spectrum phase agreement, $\cos(\Delta\varphi)$.}
  \label{fig:diagnostic-suite}
\end{figure}

Fourier statistics quantify the anticorrelation with Hi-GAL seen in fields (b) and (c) of \Cref{fig:herschel-selection}. The auto-spectra, coherence, and cross-spectrum phase compare the estimated DECaPS background with Hi-GAL scale by scale (\Cref{fig:diagnostic-suite}; summary values in \Cref{tab:pub_summary_iter73}). We estimate power-spectrum slopes by fitting the three-term model of \citet{liu2025quantitative}, $P(k)=B(k)[Ak^{-\gamma}+Ck^{-\beta}]+N_0$, in which $B(k)$ is an analytic Gaussian beam, the first term is the dust power law with slope $\gamma$, the second captures other beam-convolved sky components, and the constant $N_0$ captures scale-independent instrumental noise. $\hat{\gamma}_D$ and $\hat{\gamma}_H$ denote the dust slopes fitted to the DECaPS background and to Hi-GAL, respectively, and we adopt the standard Poisson second term $(\beta=0)$. Power-spectrum estimates are uncertain on image-size scales (few independent modes) and affected by resolution on small scales, so we summarize only over spatial scales in $[36'',120'']$. In this window, fields (b) and (c) are significantly coherent under a phase-randomization test, which compares the observed coherence with that of Hi-GAL surrogates whose Fourier phases are randomized (Appendix~F.7), with $\cos(\Delta\varphi) = -1$ throughout, indicating consistent anti-phase structure. This is consistent with dust extinction \citep{schlegel1998maps}: regions brighter at \qty{250}{\um} should more strongly attenuate diffuse optical light, yielding opposite-sign variations in Hi-GAL and DECaPS. In contrast, field (a) has weak coherence and a $\cos(\Delta\varphi)$ that changes sign across the window. This field, the filamentary frame of \Cref{fig:n14-strip}, lies on a compact H\,\textsc{ii} region in the Southern H$\alpha$ Sky Survey Atlas \citep[SHASSA;][]{gaustad2001robotic}, with an H$\alpha$ intensity roughly ten times that of fields (b) and (c); its optical background is therefore likely dominated by line emission from ionized gas rather than by light scattered or extinguished by dust. Appendix~G provides complementary figures to the experiments in this section.

\begin{table}[t]
\centering
\caption{Beam-corrected coherence and power-spectrum slope results. Fields (a)--(c) are those of \Cref{fig:herschel-selection}. The slope $\hat{\gamma}_D$ is the slope of the dust term in the power-spectrum model of \citet{liu2025quantitative}. The slope $\hat{\gamma}_H$ is from the same model fitted to Hi-GAL \qty{250}{\um}. The coherence $\rho^2$ is the strength of the cross-spectrum between our destarred background and Hi-GAL, relative to the power in each. Scale-resolved estimates are averaged over the $[36'',120'']$ window. Entries are the median over $25$ background draws with a $95\%$ interval.  $\hat{\gamma}_H$ has no draw-to-draw term because the Hi-GAL map is fixed. Coordinates $(\ell,\ b)$ are Galactic longitude and latitude.}
\label{tab:pub_summary_iter73}
\small
\setlength{\tabcolsep}{8pt}
\begin{tabular}{llccc}
\toprule
Field & $(\ell,\ b)$ & $\rho^2$ & $\hat{\gamma}_D$ & $\hat{\gamma}_H$ \\
\midrule
(a) & $(293.6^\circ,\ -1.2^\circ)$ & $0.044^{+0.033}_{-0.033}$ & $3.081^{+0.161}_{-0.161}$ & $2.493\pm0.282$ \\
(b) & $(293.3^\circ,\ -0.9^\circ)$ & $0.336^{+0.089}_{-0.088}$ & $2.487^{+0.232}_{-0.236}$ & $2.878\pm0.263$ \\
(c) & $(290.2^\circ,\ -1.0^\circ)$ & $0.278^{+0.098}_{-0.094}$ & $2.430^{+0.190}_{-0.199}$ & $2.418\pm0.291$ \\
\bottomrule
\end{tabular}
\end{table}

\subsection{Runtime} Each EM iteration requires approximately $1.44$ h, corresponding to around $144$ h ($6$ days) for $100$ iterations on an NVIDIA RTX 5090 GPU. On the same hardware, generating a background estimate using the final amortized posterior $Q_\psi$ requires approximately $0.5$ s with $25$ denoising steps. Consequently, processing a full exposure comprising $60$ frames takes on the order of $30$ s. The proposed algorithm is therefore feasible for present and future surveys that require scalable processing.

\section{Discussion}
\label{sec:discussion}

The ISM's power spectrum records how turbulence carries energy from supernovae and winds to star-forming scales, but across much of the Galactic plane it has been measured mainly from far-infrared maps with resolutions of tens of arcseconds. Our backgrounds recover known simulation slopes, yield the least-biased stellar fluxes in star-injection tests, and match far-infrared maps in multiple fields where both are resolved, indicating that optical surveys can make these measurements at finer scales.

\paragraph*{Limitations}
Our analysis has limitations owing to the data, modeling assumptions, and inference method.
First, the data constrain interpretation because the background is not a pure dust tracer: it combines starlight scattered by dust (expected to correlate with far-infrared dust emission), diffuse light dimmed by dust (expected to anticorrelate with it), ionized-gas line emission, and terrestrial sky light. A single optical band cannot separate them.

Second, because our model assumes the foreground is fully known, our analysis is vulnerable to foreground misspecification. Under misspecification, errors could compound across E- and M-steps, changing the final fixed point. Simulator misspecification has been examined for simulation-based inference \citep{cannon2022investigating, ward2022robust}, and existing techniques could help with an individual E-step, but it is unclear whether the proposed remedies can be extended to iterative model-learning procedures in their entirety.

Our analysis also assumes that the background and foreground are independent, which simplifies simulation and makes our model identifiable without any restrictions on the background. This independence assumption may be violated only mildly in limited regions of the Galactic plane, where star and dust densities do not vary by orders of magnitude, but it is not exact.
Foreground and background could instead be modeled as conditionally independent given a scalar stellar-density measure, which is easy to simulate but requires mild additional background conditions to maintain identifiability.

Third, our EM-like scheme alternates between minimizing two closely related but nonidentical objectives. Without exact E- and M-steps, it does not guarantee monotone descent. Alternating between two objectives can yield unstable training and does not ensure convergence to a stationary point of either objective. Likelihood-based convergence diagnostics are also unavailable, so evaluating success may require domain-specific criteria.

\paragraph*{Broader Relevance} Beyond astronomical background modeling, this method may be applicable whenever inference depends on an unobserved spatial field with unknown structure and a simulatable observation/corruption process. Examples include cosmic microwave background analysis \citep[see, e.g.,][]{cabella2009statistical}, satellite imaging of partially observed noisy spatiotemporal fields \citep{zhu2022spatiotemporal}, and atmospheric inversion of latent carbon fluxes from concentration measurements \citep{bertolacci2024inferring}. Standard methods rely on strong assumptions about the latent field. Learning its distribution more flexibly from data, using a simulator of the corruption process, could reduce reliance on latent-field assumptions while preserving uncertainty quantification for scientific use.

\section*{Significance Statement}
In images of the Galactic plane, the interstellar medium (ISM) exhibits a complex, spatially correlated structure that offers insight into the turbulence and dust content of the Milky Way.
Inferring the ISM's structure is challenging because its light overlaps with that of stars in the foreground.
Unlike existing methods, we separate starlight from the ISM's light without presupposing the ISM's structure; instead, we exploit a simulator of the stars, which are often simpler to model than the ISM.
Using images from the Dark Energy Camera Plane Survey, we produce maps of the ISM that agree with far-infrared dust maps and extend to finer scales than far-infrared telescopes resolve.

%%%%%%%%%%%%%%%%%%%%%%%%%%%%%%%%%%%%%%%%%%%%%%
%% Appendix---Please move all appendices to %%
%% a Supplementary file.                    %%
%%%%%%%%%%%%%%%%%%%%%%%%%%%%%%%%%%%%%%%%%%%%%%

\begin{funding}
This material is based on work supported by the National Science Foundation under Grant No.~2209720 and the U.S. Department of Energy, Office of Science, Office of High Energy Physics under Award Number DE-SC0023714.
\end{funding}

%%%%%%%%%%%%%%%%%%%%%%%%%%%%%%%%%%%%%%%%%%%%%%
%% Supplementary Material, including data   %%
%% sets and code, should be provided in     %%
%% {supplement} environment with title      %%
%% and short description. It cannot be      %%
%% available exclusively as external link.  %%
%% All Supplementary Material must be       %%
%% available to the reader on Project       %%
%% Euclid with the published article.       %%
%%%%%%%%%%%%%%%%%%%%%%%%%%%%%%%%%%%%%%%%%%%%%%
\begin{supplement}
\stitle{Appendices}
\sdescription{Appendix~A shows that the background distribution is identifiable given the foreground distribution. Appendix~B proves \Cref{prop:exact-sleep-estep} and extends a published simulation-based calibration diagnostic to random pixels. Appendix~C details how we construct the simulated backgrounds. Appendix~D details the implementation and training setup for both the simulation studies and DECaPS. Appendix~E presents additional simulation diagnostics. Appendix~F is a tutorial on the kind of Fourier analysis used in \Cref{sec:appl-decaps}. Appendix~G complements the figures in our Background Structure Preservation and Multi-Wavelength Comparison experiments.
}
\end{supplement}

\begin{supplement}
\stitle{Software}
\sdescription{Code to reproduce our results is provided as a supplement. It is also available at \url{https://github.com/gapatron/astro-background-modeling}.}
\end{supplement}

%%%%%%%%%%%%%%%%%%%%%%%%%%%%%%%%%%%%%%%%%%%%%%
%% \section*{Statement on AI use}           %%
%% Please give a full description of the    %%
%% ways in which AI was used in this        %%
%% submission. This statement should match  %%
%% verbatim a `Statement on AI use'         %%
%% paragraph entered in the AI usage        %%
%% declaration page when the paper was      %%
%% submitted.                               %%
%%%%%%%%%%%%%%%%%%%%%%%%%%%%%%%%%%%%%%%%%%%%%%
\section*{Statement on AI use}
During the preparation of this manuscript, the authors used Claude to assist with code development, verification, and language editing. Code development included testing, implementing the experimental pipeline, and generating figures. Verification involved identifying relevant references and checking mathematical results. Language editing included copyediting and proofreading to improve clarity and readability. The authors independently reviewed and validated all code outputs, references, and editing suggestions, and they take full responsibility for the accuracy and integrity of the manuscript's contents.

%%  imsart-nameyear.bst  will be used to                   %%
%%  MR numbers will be added by VTeX.                      %%
%%                                                         %%
%%  Use \cite{...} to cite references in text.             %%
%%                                                         %%
%%%%%%%%%%%%%%%%%%%%%%%%%%%%%%%%%%%%%%%%%%%%%%%%%%%%%%%%%%%%%

\bibliographystyle{imsart-nameyear} % Style BST file
\bibliography{bibliography} % Bibliography file (usually '*.bib')

\end{document}

\begin{frontmatter}
\title{Appendices for ``Simulation-Based Expectation--Maximization with Diffusion Models for Inferring Structured Backgrounds in Astronomical Images''}
\runtitle{Appendices}

\begin{aug}
  \author[A]{\fnms{Gabriel} \snm{Patr\'on}\ead[label=e1]{gapatron@umich.edu}\orcid{0009-0005-5913-6169}}
  \and
  \author[A]{\fnms{Jeffrey} \snm{Regier}\ead[label=e2]{regier@umich.edu}\orcid{0000-0002-1472-5235}}
  \address[A]{Department of Statistics, University of Michigan\\
  \printead{e1}; \printead{e2}}
\end{aug}
\end{frontmatter}

\appendix
\section{Background Identifiability}
While backgrounds can have complex, long-range, and rapidly varying structures, foregrounds are better understood and more amenable to modeling and simulation. Moreover, backgrounds and foregrounds originate from unrelated physical processes; therefore, we model them independently. For a random vector $\mathbf{V} \in \mathbb{R}^d$, where $d$ is the dimensionality of the image space, let $\phi_{\mathbf{V}}(t) = \mathbb{E}\!\left[e^{\,i\,t^{\top}\mathbf{V}}\right]$ for $t \in \mathbb{R}^d$ denote its characteristic function.
\begin{proposition}[Background identifiability]
\label{prop:identifiability}
Let $\mathbf{X} = \mathbf{Z} + \mathbf{S}$ be the image model of Equation~(8) of the main text, in which the background $\mathbf{Z}$ and the foreground $\mathbf{S}$ are mutually independent. Suppose that the distribution of $\mathbf{S}$ is known and that $\phi_{\mathbf{S}}(t)\neq 0$ for all $t$. Then the distribution of $\mathbf{Z}$ is determined by the distribution of $\mathbf{X}$.
\end{proposition}
\begin{proof}
By the model and the independence of $\mathbf{Z}$ and $\mathbf{S}$,
\begin{align*}
\phi_{\mathbf{X}}(t) &= \mathbb{E}\!\left[e^{\,i\,t^{\top}\mathbf{Z}}\,e^{\,i\,t^{\top}\mathbf{S}}\right]\\
          &= \mathbb{E}\!\left[e^{\,i\,t^{\top}\mathbf{Z}}\right]\mathbb{E}\!\left[e^{\,i\,t^{\top}\mathbf{S}}\right]\\
          &= \phi_{\mathbf{Z}}(t)\phi_{\mathbf{S}}(t).
\end{align*}
Since $\phi_{\mathbf{S}}(t)$ is known and non-vanishing,
\begin{align*}
\phi_{\mathbf{Z}}(t) &= \frac{\phi_{\mathbf{X}}(t)}{\phi_{\mathbf{S}}(t)},
\end{align*}
and a characteristic function determines the distribution of a random vector.
\end{proof}

\section{Theoretical Results}
\begin{restated}[Exactness of the sleep E-step]
Suppose $P_0(dx) \ll P_{\pi^{(k)}}(dx)$. Then,
\[
\mathbb{E}_{\mathbf{X}\sim P_{\pi^{(k)}}}
\left[
D_{\mathrm{KL}}
\left(
P_{\pi^{(k)}}(\cdot\mid \mathbf{X})
\,\middle\|\,
Q_{\psi^{(k+1)}}(\cdot\mid \mathbf{X})
\right)
\right]
=0
\]
implies that
\[
\mathbb{E}_{\mathbf{X}\sim P_0}
\left[
D_{\mathrm{KL}}
\left(
Q_{\psi^{(k+1)}}(\cdot\mid \mathbf{X})
\,\middle\|\,
P_{\pi^{(k)}}(\cdot\mid \mathbf{X})
\right)
\right]
=0.
\]
\end{restated}
\begin{proof}
Suppose the former expectation is zero. Define the nonnegative measurable function
\[
g(\mathbf{X})
:=
D_{\mathrm{KL}}
\left(
P_{\pi^{(k)}}(\cdot\mid \mathbf{X})
\,\middle\|\,
Q_{\psi^{(k+1)}}(\cdot\mid \mathbf{X})
\right).
\]
Then
\[
\int g(\mathbf{X})\,P_{\pi^{(k)}}(d\mathbf{X})=0,
\]
so
\[
g(\mathbf{X})=0
\qquad
P_{\pi^{(k)}}\text{-almost everywhere}.
\]
Because the KL divergence between two probability measures is zero if and only if the measures are equal, it follows that
\[
Q_{\psi^{(k+1)}}(\cdot\mid \mathbf{X})
=
P_{\pi^{(k)}}(\cdot\mid \mathbf{X})
\qquad
P_{\pi^{(k)}}\text{-almost everywhere}.
\]

Let $N$ denote the exceptional set on which this equality may fail.
Then $P_{\pi^{(k)}}(\mathbf{X}\in N)=0$. Since $P_0(dx) \ll P_{\pi^{(k)}}(dx)$, we also have $P_0(\mathbf{X}\in N)=0$. Therefore,
\[
Q_{\psi^{(k+1)}}(\cdot\mid \mathbf{X})
=
P_{\pi^{(k)}}(\cdot\mid \mathbf{X})
\qquad
P_0\text{-almost everywhere}.
\]
It follows that
\[
D_{\mathrm{KL}}
\left(
Q_{\psi^{(k+1)}}(\cdot\mid \mathbf{X})
\,\middle\|\,
P_{\pi^{(k)}}(\cdot\mid \mathbf{X})
\right)
=0
\qquad
P_0\text{-almost everywhere},
\]
and hence its expectation under $P_0$ is zero.
\end{proof}

\subsection{Amortized Random-Pixel VSBC}
The variational simulation-based calibration (VSBC) diagnostic was proposed by \citet{yao2018yes} to evaluate the quality of marginal variational approximations. We extend the VSBC diagnostic to marginals at randomly selected pixels; we call this extension amortized VSBC (AVSBC).
\begin{proposition}[Random-pixel calibration]
If the amortized variational posterior is well-calibrated for each fixed marginal component (pixel), then the distribution of posterior quantiles computed over randomly selected pixels also converges to the uniform distribution as the number $N$ of variational samples per draw increases.
\end{proposition}
\begin{proof}
Let $\theta$ denote the value of a marginal component $\theta_J$ of $\Theta$, with pixel index $J$ drawn uniformly at random from $\{1,\ldots,d\}$, independently of the simulated data, and let $\hat{u}(\theta^{(0)})$ denote the estimated posterior quantile of its true value $\theta^{(0)}$. Then
\begin{align*}
    \lim_{N \rightarrow \infty} P(\hat{u}(\theta^{(0)}) \leq x)
    &= \lim_{N \rightarrow \infty} \sum_{r=1}^{d} P(\hat{u}_r(\theta_r^{(0)}) \leq x \mid J = r) P(J = r) \\
    &= x
\end{align*}
for every $x\in[0,1]$, since each marginal is calibrated by assumption.
\end{proof}

The extended result suggests \Cref{alg:AVSBC}.

\leavevmode
\begin{algorithm}[H]
\caption{Amortized Variational Simulation-Based Calibration (AVSBC)}
\label{alg:AVSBC}
\begin{algorithmic}[1]
    \REQUIRE $p(\Theta)$ prior distribution, $p(y \mid \Theta)$ data-generating mechanism, $d$ pixels in the masked region, $n$ simulated observations of $(\Theta, y)$, $M$ replications of the experiment, $N$ variational samples per simulated observation.
    \STATE Fit amortized variational distribution $\hat{q}(\Theta \mid y)$ to observations
    \FOR{$i \in \{1, \ldots, M\}$}
        \STATE Draw $\Theta^{(0)}_i \sim p(\Theta)$
        \STATE Draw $y_i \sim p(y \mid \Theta^{(0)}_i)$
        \STATE Draw pixel index $r_i$ uniformly from $\{1,\ldots,d\}$
        \STATE Draw $N$ samples $\Theta^*_{i1},\ldots,\Theta^*_{iN} \sim \hat{q}(\Theta \mid y_i)$
        \STATE Compute $\hat{u}_i = \frac{1}{N}\sum_{j=1}^{N} I_{\theta^{(0)}_{i,r_i}>\theta^*_{ij,r_i}}$, where $\theta^{(0)}_{i,r_i}$ and $\theta^*_{ij,r_i}$ are pixel $r_i$ of $\Theta^{(0)}_i$ and $\Theta^*_{ij}$
    \ENDFOR
    \RETURN Random-pixel quantile estimates $\hat{u}_1,\ldots,\hat{u}_M$
\end{algorithmic}
\end{algorithm}

\section{Background Simulation}
\label{app:processes}
\subsection{Gaussian Random Field}
\label{app:grf}

The background is a stationary Gaussian field on a periodic $N\times N$ grid with $N=192$,
specified by its spectral density rather than a covariance kernel. Let
$\mathbf{k}=(k_r,k_c)$ run over the discrete Fourier frequencies in cycles per
pixel. We take the isotropic power law
\[
P(\mathbf{k})=\|\mathbf{k}\|^{-\gamma}
\]
with $P(\mathbf{0})=0$ so that every realization has mean exactly zero. $P$ is
positive at all other frequencies, so nothing is clipped or truncated.

To draw a field we give each frequency an independent complex Gaussian
coefficient,
\[
W_{\mathbf{k}}=\tfrac{1}{\sqrt{2}}(A_{\mathbf{k}}+iB_{\mathbf{k}}),
\qquad A_{\mathbf{k}},B_{\mathbf{k}}\overset{\text{iid}}{\sim}\mathcal{N}(0,1),
\]
and set $Z=\operatorname{Re}\mathcal{F}^{-1}\{\sqrt{P}\,W_{\mathbf{k}}\}$. Because
$Z$ is a linear function of jointly Gaussian variables, it is exactly
multivariate Gaussian. 

Under NumPy's inverse-FFT convention the resulting covariance is
\[
C(\mathbf{h})=\frac{1}{2N^{2}}\,\mathcal{F}^{-1}\{P\}(\mathbf{h}),
\]
a single function of the pixel offset $\mathbf{h}$. In our experiments in Section~5.1, we used $\gamma=3.0$.

\paragraph*{Sampling the GRF Posterior}
Each $64\times64$ patch is split into its $32\times32$ masked interior $Z_m$ and
the surrounding border $Z_b$. Every entry of the three covariance blocks
$K_{mm}$, $K_{bb}$, $K_{mb}$ is one evaluation of $C$ at the offset between the
two pixels, taken modulo $N$ because the grid is periodic. The blocks are
therefore the exact covariances of the field that was simulated, not a
discretization of some other kernel, and
\[
Z_m\mid Z_b\;\sim\;\mathcal{N}\!\left(K_{mb}K_{bb}^{-1}Z_b,\;\;
K_{mm}-K_{mb}K_{bb}^{-1}K_{bm}\right)
\]
holds exactly. This is the reference distribution against which the masked-region
calibration experiments are scored.

\subsection{Perlin Noise}
\label{app:perlin_noise}

To generate Perlin noise, we overlay a regular grid onto the space where the noise function is evaluated. Each grid vertex is assigned a random unit gradient vector.
For a given point $ \mathbf{p} = (x, y) $ in continuous space, let $ (i, j) = (\lfloor x \rfloor, \lfloor y \rfloor) $ and identify the four surrounding grid vertices:
\[
\mathbf{p}_{00} = (i, j), \quad \mathbf{p}_{10} = (i+1, j), \quad
\mathbf{p}_{01} = (i, j+1), \quad \mathbf{p}_{11} = (i+1, j+1).
\]
For each vertex $ \mathbf{p}_{ab} $, $ a, b \in \{0, 1\} $, with gradient vector $ \mathbf{g}_{ab} $, we compute the displacement vector from the vertex to the evaluation point:
\[
\mathbf{d}_{ab} = \mathbf{p} - \mathbf{p}_{ab}.
\]
The influence of each vertex is given by the dot product of its gradient vector and the displacement vector:
\[
\xi_{ab} = \mathbf{g}_{ab} \cdot \mathbf{d}_{ab}.
\]
These dot products determine how much each gradient vector contributes to the final noise value at $ \mathbf{p} $.
To obtain smooth transitions, we interpolate between the four values $ \xi_{00}, \xi_{10}, \xi_{01}, \xi_{11} $ using smoothed weights rather than plain bilinear weights, which would produce artifacts.
We define the fade function $ f(t) $, commonly used in Perlin noise:
\[
f(t) = 6t^5 - 15t^4 + 10t^3,
\]
which ensures smooth derivatives at integer values.
Using this, we compute interpolation weights for the $ x $ and $ y $ distances from the grid:
\[
u = f(x - i), \quad v = f(y - j).
\]
We then interpolate along the $ x $-direction:
\[
\xi_{x0} = (1 - u) \xi_{00} + u \xi_{10},
\]
\[
\xi_{x1} = (1 - u) \xi_{01} + u \xi_{11}.
\]

Finally, we interpolate along the $ y $-direction:
\[
\xi = (1 - v) \xi_{x0} + v \xi_{x1}.
\]

This gives the Perlin noise value at $ (x,y) $.

\paragraph*{Sampling the Perlin Posterior}
We put the mask such that exactly one of the grid vertices is inside the mask,
with the other four surrounding vertices outside. Since each pixel's value only
depends on the gradients at the vertices of the square that it sits in, the
gradients outside the mask are known, but the gradient at the interior vertex is
unknown. The field is linear in this gradient; if we write this as
$(\cos\Theta,\sin\Theta)$, then every masked pixel is
\[
Z_j=a_j+r_j\cos(\Theta-\phi_j),
\]
where $a_j$, $r_j$ and $\phi_j$ are constants based on the known gradients. Thus
the masked area can be regarded as a one-parameter family, and the prior
$\Theta\sim\operatorname{Uniform}(0,2\pi)$ remains unchanged by conditioning on
the border. Sampling the posterior involves picking just one angle. For every
pixel, the marginal distribution function is
\[
F_j(x)=1-\pi^{-1}\arccos\!\big((x-a_j)/r_j\big), \quad x\in[a_j-r_j,\,a_j+r_j],
\]
and the calibration check evaluates $F_j$ at the true pixel value. The pixels
adjacent to the interior vertex have $r_j=0$; they are determined by the border
pixels and are omitted from the check.

\subsection{Student-\texorpdfstring{$t$}{t} Process}
\label{app:tprocess}

The Student-$t$ process is a heavy-tailed analogue of a Gaussian random field. For any finite set of locations
$\mathbf{s}_1,\ldots,\mathbf{s}_n$, the corresponding field values
\[
\mathbf{Z}
=
\left(Z(\mathbf{s}_1),\ldots,Z(\mathbf{s}_n)\right)^\top
\]
follow a multivariate Student-$t$ distribution:
\[
\mathbf{Z}
\sim
t_{\nu}(\boldsymbol{\mu}, K),
\]
where $\nu$ is the degrees-of-freedom parameter, $\boldsymbol{\mu}$ is the location vector, and $K$ is the scale matrix induced by the covariance kernel.

Equivalently, a Student-$t$ process can be represented as a scale mixture of Gaussian random fields. We draw a single global scale variable
\[
\tau \sim \mathrm{Gamma}\left(\frac{\nu}{2}, \frac{\nu}{2}\right),
\]
where the second argument denotes the rate parameter. Conditional on $\tau$, we draw
\[
Z(\cdot) \mid \tau
\sim
\mathrm{GRF}\left(0, \frac{1}{\tau} k(\cdot,\cdot)\right).
\]
Thus, if
\[
G(\cdot) \sim \mathrm{GRF}(0,k),
\]
then a Student-$t$ process draw can be written as
\[
Z(\cdot) = \frac{G(\cdot)}{\sqrt{\tau}}.
\]

In our simulations, $G$ is a zero-mean squared-exponential Gaussian random field with length scale $\ell=12$, and we use $\nu=5$. The squared-exponential covariance is
\[
k(\mathbf{s},\mathbf{s}')
=
\exp\left(
-\frac{\|\mathbf{s}-\mathbf{s}'\|^2}{2\ell^2}
\right).
\]
The resulting process has the same spatial correlation structure as the corresponding Gaussian random field, but with heavier marginal tails and image-to-image variation in the overall amplitude.

\paragraph*{Sampling the $t$-Process Posterior} For posterior sampling, let $Z_b$ denote the observed border pixels and $Z_m$ the masked interior pixels. The conditional posterior is again multivariate Student-$t$:
\[
Z_m \mid Z_b
\sim
t_{\nu+n_b}
\left(
\mu_{m \mid b},
c\,\Sigma_{m \mid b}
\right),
\]
where $n_b$ is the number of observed border pixels,
\[
\mu_{m \mid b}
=
K_{mb}K_{bb}^{-1}Z_b,
\]
\[
\Sigma_{m \mid b}
=
K_{mm} - K_{mb}K_{bb}^{-1}K_{bm},
\]
and
\[
c
=
\frac{\nu + q}{\nu+n_b},
\qquad
q
=
Z_b^\top K_{bb}^{-1} Z_b.
\]
Thus, compared with the Gaussian random field posterior, the posterior mean has the same form, but the posterior covariance is rescaled by a data-dependent factor $c$.

\subsection{Log-Gaussian Random Field}
\label{app:log_gaussian}

The log-Gaussian random field is obtained by exponentiating a Gaussian random field. Let
\[
G(\cdot) \sim \mathrm{GRF}(0,k),
\]
and define the positive-valued process
\[
Z(\mathbf{s}) = \exp\left(G(\mathbf{s})\right).
\]
Then, for any finite collection of locations $\mathbf{s}_1,\ldots,\mathbf{s}_n$,
\[
\log \mathbf{Z}
=
\left(\log Z(\mathbf{s}_1),\ldots,\log Z(\mathbf{s}_n)\right)^\top
\sim
\mathcal{N}(\mathbf{0},K).
\]
Equivalently, $\mathbf{Z}$ follows a multivariate log-normal distribution.

In our simulations, the latent Gaussian field $G$ is an anisotropic squared-exponential Gaussian random field. Let
\[
\mathbf{s} = (r,c)
\]
denote row and column coordinates. The anisotropic squared-exponential covariance is
\[
k(\mathbf{s},\mathbf{s}')
=
\exp\left[
-\frac{1}{2}
\left\{
\frac{(r-r')^2}{\ell_r^2}
+
\frac{(c-c')^2}{\ell_c^2}
\right\}
\right],
\]
where $\ell_r$ and $\ell_c$ control the correlation lengths along the row and column directions. In our simulations, we use
\[
\ell_r = 18,
\qquad
\ell_c = 6.
\]
Thus, the latent Gaussian field has longer-range dependence along one axis than the other.

After sampling the latent field $G$, the observed background is generated as
\[
Z(\mathbf{s}) = \exp(G(\mathbf{s})).
\]
This produces strictly positive, right-skewed backgrounds. If $G(\mathbf{s})$ has unit marginal variance, then the marginal mean and variance of $Z(\mathbf{s})$ are
\[
\mathbb{E}[Z(\mathbf{s})]
=
\exp\left(\frac{1}{2}\right),
\]
and
\[
\operatorname{Var}(Z(\mathbf{s}))
=
\left(\exp(1)-1\right)\exp(1).
\]

\paragraph*{Sampling the Log-GRF Posterior} Posterior sampling remains analytically tractable in log space. Let $Z_b$ denote the observed border pixels and $Z_m$ the masked interior pixels. Since
\[
G_b = \log Z_b
\]
is observed exactly, we first compute the Gaussian random field posterior
\[
G_m \mid G_b
\sim
\mathcal{N}(\mu_{m \mid b},\Sigma_{m \mid b}),
\]
where
\[
\mu_{m \mid b}
=
K_{mb}K_{bb}^{-1}G_b,
\]
and
\[
\Sigma_{m \mid b}
=
K_{mm} - K_{mb}K_{bb}^{-1}K_{bm}.
\]
Samples from the posterior over the original positive-valued background are then obtained by exponentiation:
\[
Z_m = \exp(G_m).
\]
Therefore, the posterior is Gaussian in log space and log-normal in the original background intensity scale.

\section{Implementation Details}

\subsection{Simulation Studies}
For each simulated background class, we generate $40{,}000$ independent $192\times192$-pixel fields. We use $30{,}000$ fields for training and $5{,}000$ for validation, and hold out $5{,}000$ fields for final evaluation. The inference networks operate on a centered $64\times64$-pixel crop, where the central $32\times32$-pixel region is treated as unobserved, and the surrounding pixels provide conditioning information. Each example consists of the masked background crop, the binary mask, and the observed exterior pixels.

For the EM convergence studies, we use the same setup as in the first simulation study. For evaluating flux-recovery bias and structure preservation, we draw $2{,}700$ samples per slope using the Fourier-domain construction of \Cref{app:grf} with the power spectrum $\gamma$ such that $P(\mathbf{k})\propto|\mathbf{k}|^{-\gamma}$ for $\mathbf{k}\neq\mathbf{0}$, and $P(\mathbf{0})=0$ to enforce a zero-mean field.

\paragraph*{Models Fitted in the Recovery Experiments}
Each of the three background families is fitted with the same three methods on
$64\times64$ patches with a $32\times32$ masked interior, cropped from $192\times192$
fields. Training, validation and test splits hold $30{,}000$, $5{,}000$ and
$5{,}000$ patches, generated with separate seeds.

\emph{Conditional diffusion.} The interior is rendered at resolution $32 \times 32$ by employing a
U-Net model with five levels and channel dimensions $(128,128,256,256,512)$ and
a convolution layer within each block; self-attention is only applied on the coarsest
level. The conditioning is the border patch and the binary mask, first run through a
$\operatorname{PixelUnshuffle}(2)$ layer and then three
$3 \times 3$ convolutions with SiLU activations to 32 channels, concatenated
along the channel dimension with the noisy interior. Training is done through a DDPM,
with 200 timesteps, a squared-cosine schedule, and the $v$-prediction target under an MSE loss; the inputs are normalized with
an $\operatorname{asinh}$ transform. The inference algorithm is DDIM,
with 200 timesteps and $\eta = 0$. Optimization is done using AdamW with learning rate $10^{-4}$
and batch size 64 for 50 epochs, with a cosine schedule and 500 warmup steps.

\emph{Conditional VAE.} The VAE is a convolutional encoder--decoder with a 64-dimensional
latent and a single Gaussian pixel decoder, with batch normalization and
LeakyReLU$(0.2)$ throughout. The border and mask are encoded twice, once into the
recognition network and once into the latent prior. The KL term carries unit
weight. Optimization matches the diffusion model: AdamW with learning rate $10^{-4}$, batch size
64, 50 epochs, cosine schedule with 500 warmup steps.

\emph{LPI.} The baseline is a Gaussian posterior estimated from $5{,}000$
training patches, per field, around the masked region using a sliding window. We shrunk the sample covariance toward its diagonal at weight $0.05$ and add a ridge term  $10^{-7}$ jitter to stabilize the inverse.

Checkpoints are selected by best validation MSE. Scoring uses $10$ reruns of $250$ fields each.

\subsection{DECaPS}

Our simulated foregrounds are $1024\times512$ pixels. The conditional diffusion model uses a $v$-prediction objective with 100 timesteps for training, and a 25-step diffusion chain to infer background estimates across DECaPS CCD exposures. The EM loop runs for $K=100$ iterations. The algorithm is initialized with $3{,}000$ constant synthetic backgrounds perturbed by Gaussian noise. Synthetic backgrounds continue to be added in decreasing numbers at later iterations, down to a floor of $200$ per iteration, which empirically improves stability across iterations. To accelerate training, the network weights at each EM iteration are initialized from those of the previous iteration. Foreground--background pairings are re-randomized between EM iterations, with the foreground library split 90/10 into training and validation foregrounds. For optimization stability, we normalize inputs and targets using an inverse hyperbolic sine transform, whose linear-to-logarithmic transition compresses high-dynamic-range astronomical fluxes \citep{lupton1999modified}.

\paragraph*{Foreground Simulator}

Training foregrounds are extracted directly from the dataset and not
simulated parametrically. Given a selected CCD, we first subtract a per-column
median sky that is computed on every fourth row and clip below zero,
\[
F=\max\!\left(\text{raw}-\operatorname{median}_{\text{col}}(\text{raw}),\;0\right),
\]
where the clipping and rescaling to the model grid are done only after the
native-resolution sky subtraction. We subtract the sky per column rather than
globally because DECam images have readout signal that is correlated along columns: on representative flat CCDs the
dispersion of column medians is 7--10 times higher than what would be
expected due to pixel noise, while the dispersion of row medians is within
a factor of two.

The collection of CCDs used for training is a fixed list of $3{,}762$ CCDs from 98
exposures selected by inspection. Every individual CCD was visually inspected
and included in the list if its background was roughly constant throughout the
frame. If a CCD showed an apparent gradient or any large-scale emission,
it was removed from the list.

Selecting approximately flat-background frames is what justifies using the per-column median as a sky estimate: the extraction is designed to isolate stellar flux on frames where the background contributes no large-scale structure of its own.

\paragraph*{Network and Training Setup}
The background is modeled with a 2D U-Net architecture that has nine resolution
blocks, each consisting of a single layer, channel widths $(32,32,64,64,128,128,256,256,256)$, and
self-attention on two of the blocks. The noisy sample and the conditioning image
are concatenated along the channel dimension. Exposures are modeled at resolution
$1024\times512$, downsampled from the native $4096\times2048$. The inputs are normalized as
$\operatorname{asinh}\!\left((x-\mu)/\sigma\right)$ with $\mu=406.23$ and
$\sigma=355.5$, both of which are saved in the checkpoint.

The training procedure involves a DDPM with 100 timesteps, a squared-cosine
noise schedule, and $v$-parameterization without clipping of the predicted
sample. In each EM iteration, we train for 15 epochs using AdamW with learning
rate of $10^{-4}$ and batch size 16, annealing the learning rate using a cosine
schedule over all training steps; exponential
moving average and early stopping are not used. In the first iteration,
training is cold-started and lasts for 40 epochs, while further iterations are
warm-started using the previous iteration's weights, which is why the epoch
budget decreases. We have a pool of $3{,}762$ empirical foregrounds and $6{,}200$
backgrounds. The backgrounds are sampled with 25 steps during inference.

\section{Simulation Diagnostics}
\subsection{AVSBC Diagnostics}

\begin{figure}[t]
    \centering
    \includegraphics[width=\linewidth]{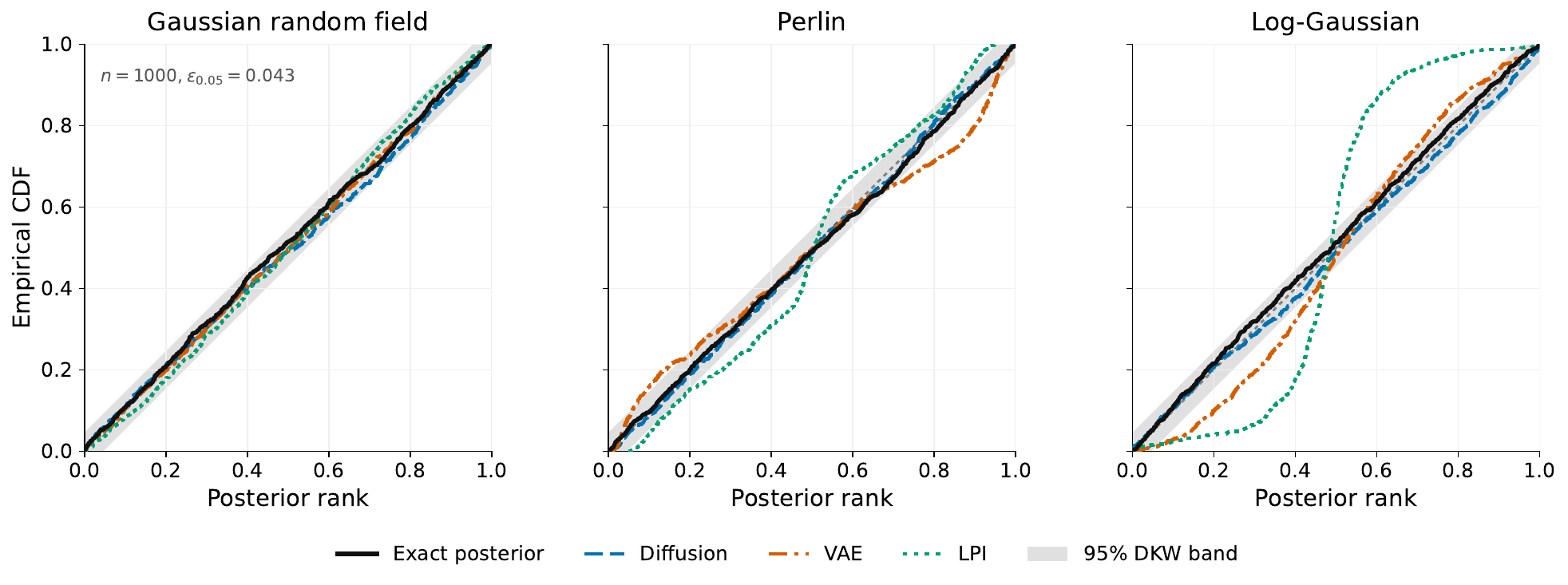}
    \caption{AVSBC of random pixels inside the masked region. On GRFs, all models perform well. However, diffusion models outperform LPI and VAE methods at estimating pixel posterior marginals for Perlin fields (VAE underdispersed, LPI overdispersed) and log-Gaussian fields (both overdispersed).}
    \label{fig:vsbc-diagnostic}
\end{figure}

\Cref{fig:vsbc-diagnostic} displays the results of the AVSBC diagnostic for randomly selected pixels inside the masked region. Local pixel-wise infilling (LPI), variational autoencoders (VAEs), and diffusion models are reasonably calibrated for Gaussian random fields (GRFs). However, only the diffusion-based amortized posteriors are calibrated for Perlin and log-Gaussian fields.

\subsection{EM Simulation}

\begin{figure}[t]
    \centering
    \includegraphics[width=\linewidth]{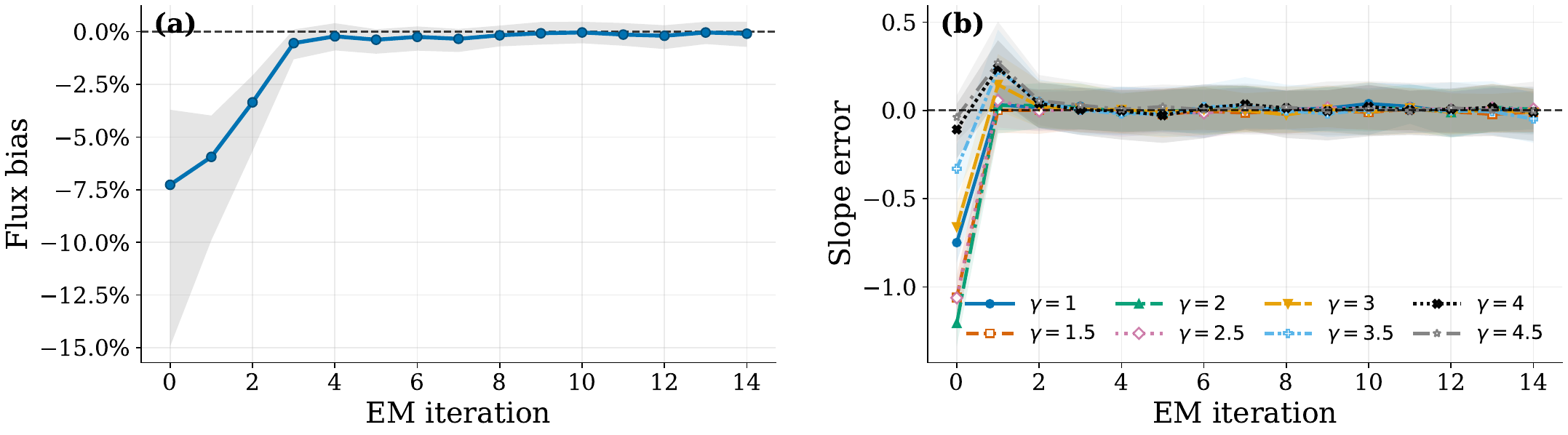}
    \caption{(Left) Flux-recovery bias as a function of iteration. The recovered stellar flux becomes progressively less biased and stabilizes around zero with increasing iterations. (Right) Power-spectrum slope errors are corrected across all slope components.}
    \label{fig:mixture-diagnostics}
\end{figure}

\Cref{fig:mixture-diagnostics} shows the source-injection flux-recovery bias and power-spectrum slope bias as a function of EM iteration. Both are useful diagnostics relevant to applications: the flux bias measures the quality of our photometry given true flux values, and the power-spectrum slope bias indicates how well we preserve the multiscale spatial structure. The error in both decreases toward zero as EM iterations proceed. Thus, stellar fluxes can be recovered more precisely, and the multiscale spatial structure is correctly preserved.

\section{Fourier Statistics}
\label{app:fourier}
We use Fourier spectra to compare the DECaPS background estimates with the Hi-GAL \qty{250}{\um} maps. Here we define the statistics used in the comparison and the randomization test used to assess their significance.

\subsection{The Two Fields}

Let $D$ be a DECaPS background estimate and $H$ the corresponding Hi-GAL \qty{250}{\um} image on a common grid. Both maps trace dust in their own way; dust can either attenuate light through extinction or produce diffuse scattered light, while the Hi-GAL map shows the far-infrared thermal emission of dust. For this reason, we will search for common structure between these two maps without any assumptions regarding their relative scales.

\subsection{The Periodogram and the Angular-Scale Convention}

For an image $D$ of size $N_x\times N_y$, we use the discrete Fourier transform
\begin{equation}
\widetilde D(k_x,k_y)
=\sum_{x=0}^{N_x-1}\sum_{y=0}^{N_y-1}
D(x,y)e^{-2\pi i(k_xx+k_yy)}.
\label{eq:dft}
\end{equation}
The frequencies $k_x$ and $k_y$ are in cycles per pixel. We use $k=(k_x^2+k_y^2)^{1/2}$ for the radial frequency.

Each Fourier coefficient has an amplitude $|\widetilde D|$ and a phase $\arg\widetilde D$. The periodogram, $|\widetilde D|^2$, measures the power at each frequency. The phases carry information about where structures appear in the image.

\begin{figure}[htbp]
\centering
\includegraphics[width=\linewidth]{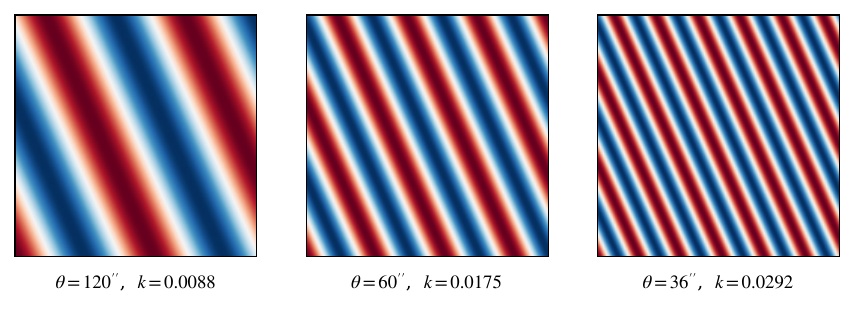}
\caption{Spatial frequency and its corresponding angular wavelength.}
\label{fig:angular-scale}
\end{figure}

We convert frequency to angular wavelength using
\begin{equation}
\theta=\frac{p}{k},
\label{eq:angular-scale}
\end{equation}
where $p$ is the pixel scale in arcseconds per pixel and $\theta$ is in arcseconds. Thus, higher frequencies correspond to smaller angular scales.
For $p=1.052''$/pixel, $k=0.1$ cycles/pixel corresponds to $\theta=10.52''$ (\Cref{fig:angular-scale}).

\begin{figure}[htbp]
\centering
\includegraphics[width=\linewidth]{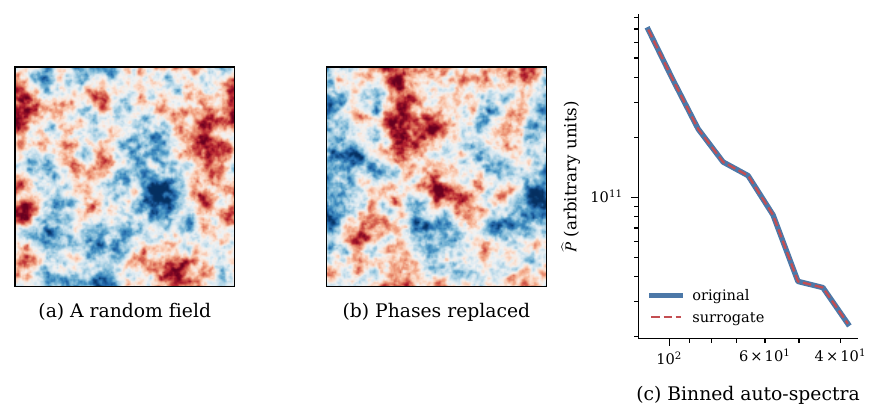}
\caption{Images with the same Fourier amplitudes need not have the same spatial structure.}
\label{fig:amplitude-phase}
\end{figure}

\paragraph*{Example: Amplitude and Phase}
Two images can have the same periodogram yet have different structures.
For instance, translating an image changes its phases while keeping its amplitudes invariant. Scrambling the phases will still leave the periodogram the same while altering the structure of the image significantly (\Cref{fig:amplitude-phase}). This is why it is not enough to just match the periodograms.

\subsection{Isotropic Annular Binning}

\begin{figure}[htbp]
\centering
\includegraphics[width=\linewidth]{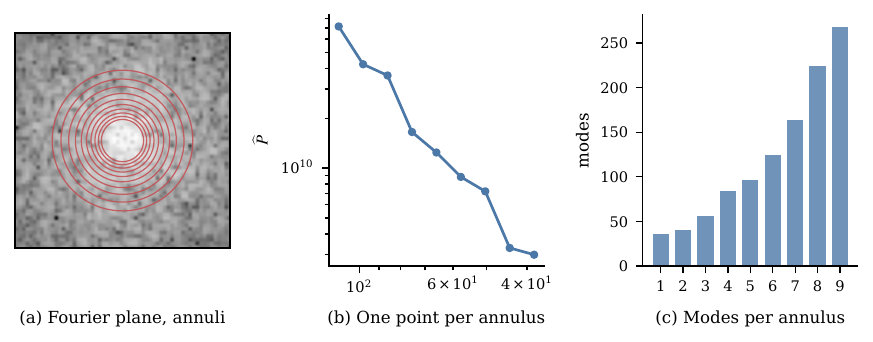}
\caption{Azimuthal averaging over annuli in the Fourier plane.}
\label{fig:annular-binning}
\end{figure}

We average periodogram values and cross-products over annuli of constant radial frequency, a procedure also called azimuthal averaging.
Let $A_i$ be the set of Fourier modes in the $i$th annulus, and let $n_i$ be the number of modes in it. The same bins are used for both images. This reduces the two-dimensional spectra to functions of $k$ (\Cref{fig:annular-binning}), at the cost of losing directional information. The zero-frequency mode is excluded.

\subsection{Auto-Spectrum, Cross-Spectrum, and Coherence}

\begin{figure}[htbp]
\centering
\includegraphics[width=\linewidth]{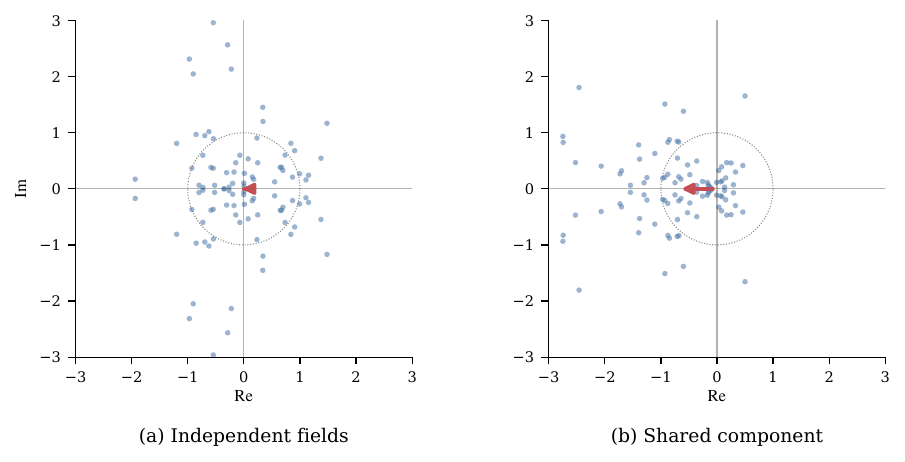}
\caption{Averaging cross-products allows contributions with opposing phases to cancel. In the Fourier plane, azimuthally averaging modes cancels the imaginary part when the fields are real. (a) Fourier modes of two spatially uncorrelated fields, with the red arrow representing their average. (b) Modes of spatially correlated fields generally result in higher absolute magnitudes.}
\label{fig:averaging-order}
\end{figure}

For each annulus, we calculate
\begin{align}
\widehat P_D(k_i)&=\frac{1}{n_i}\sum_{\mathbf k\in A_i}|\widetilde D(\mathbf k)|^2,\\
\widehat P_H(k_i)&=\frac{1}{n_i}\sum_{\mathbf k\in A_i}|\widetilde H(\mathbf k)|^2,\\
\widehat P_{DH}(k_i)&=\frac{1}{n_i}\sum_{\mathbf k\in A_i}
\widetilde D(\mathbf k)\widetilde H(\mathbf k)^*.
\label{eq:cross}
\end{align}
The first two are the auto-spectra (\Cref{fig:annular-binning}); the third is the cross-spectrum.
The star denotes complex conjugation. We use the magnitude-squared coherence
\begin{equation}
\widehat\rho^2(k_i)
=\frac{|\widehat P_{DH}(k_i)|^2}
{\widehat P_D(k_i)\widehat P_H(k_i)}.
\label{eq:coherence}
\end{equation}
Coherence lies between zero and one when both auto-spectra are nonzero.
It measures the strength of the cross-spectrum relative to the power in the two images. Because we square the cross-spectrum, strong positive and strong negative correspondence both give high coherence. To distinguish the two, we also report the cross-spectrum phase $\Delta\varphi(k_i)=\arg\widehat P_{DH}(k_i)$: $\cos\Delta\varphi(k_i)$ is $+1$ when the two images vary in phase at that scale and $-1$ when they vary in anti-phase. Because the images are real, each annulus is conjugate-symmetric in the full Fourier plane, so the azimuthal average is real and $\Delta\varphi(k_i)$ is either $0$ or $\pi$ (\Cref{fig:averaging-order}).

\subsection{Preprocessing}
\label{app:fourier-prep}

\begin{figure}[htbp]
\centering
\includegraphics[width=\linewidth]{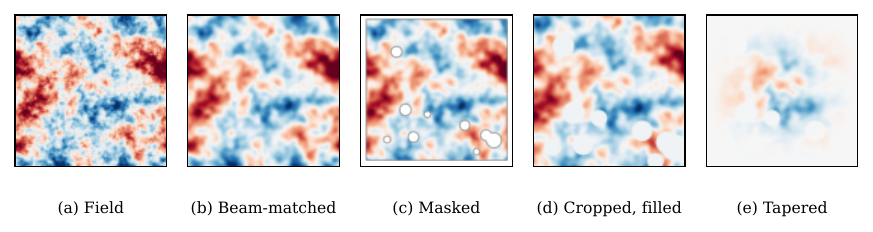}
\caption{Preprocessing steps before spectral estimation.}
\label{fig:prep-chain}
\end{figure}

Before Fourier analysis, the DECaPS and Hi-GAL images are prepared in five steps (\Cref{fig:prep-chain}): the images are projected onto a common grid; they are brought to a common resolution (beam matching); unreliable pixels are masked; the images are cropped and the masked pixels are filled; and the image edges are tapered to reduce edge artifacts in the discrete Fourier transform. All statistics are computed from the resulting images, so they include any effects of these steps.

\subsection{Summary Statistic}
\label{app:fourier-estimand}
Our summary statistic is the mean magnitude-squared coherence over nine frequency bins corresponding to angular scales between $36''$ and $120''$:
\begin{equation}
\widehat\Gamma=\frac{1}{9}\sum_{i=1}^{9}\widehat\rho^2(k_i).
\label{eq:estimand}
\end{equation}
Each bin receives equal weight. We exclude larger scales, where the finite image contains relatively few modes, and smaller scales, where instrumental resolution becomes important. Unrelated images can have nonzero sample coherence, so we use a randomization test to interpret the observed value.

\subsection{The Phase-Randomization Test}
\label{app:phase-test}

\begin{figure}[t]
\centering
\includegraphics[width=0.52\linewidth]{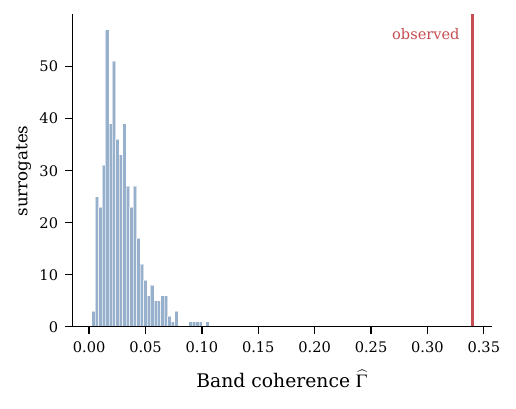}
\caption{Phase-randomized Hi-GAL surrogates used to assess the observed coherence with DECaPS.}
\label{fig:phase-null}
\end{figure}

\paragraph*{Null Hypothesis}
We compare the observed coherence with that obtained after randomizing the Fourier phases of the Hi-GAL image. In each surrogate, the Fourier amplitudes are kept fixed and new phases are drawn uniformly from $[0,2\pi)$ (\Cref{fig:phase-null}). Conjugate Fourier coefficients are paired so that the resulting image is real. We keep the zero-frequency coefficient fixed.

The null is that, conditional on the observed Fourier amplitudes, the nonredundant phases are independent and uniformly distributed. Randomization preserves the Hi-GAL periodogram but changes the positions of its structure by randomizing its phases. The DECaPS background estimate remains fixed.

For each surrogate $H^{(b)}$, we recompute $\widehat\Gamma$. The conditional $p$-value is the probability, under the random-phase null, of obtaining a statistic at least as large as the observed one:
\begin{equation}
p_{\mathrm{phase}}
=\Pr\!\left(\widehat\Gamma^{\mathrm{sur}}
\geq\widehat\Gamma_{\mathrm{obs}}\mid
D,\ |\widetilde H|\right).
\label{eq:pphase}
\end{equation}
Here the image geometry, processing, and frequency bins are also held fixed.

\paragraph*{Monte Carlo $p$-Value}
With $N$ surrogates, let $r$ be the number whose summary statistic is at least as large as the observed value. We report
\begin{equation}
\widehat p=\frac{r+1}{N+1}.
\label{eq:mcp}
\end{equation}
The added one accounts for the observed image in the Monte Carlo rank test. A small value indicates that the observed coherence is unusual under the random-phase null. The randomized images have the same Fourier amplitudes as the original Hi-GAL image but different phases. Some will have nonzero coherence with DECaPS by chance. The test compares the observed coherence with the distribution over these surrogate images.

\paragraph*{Results}
We drew $2{,}000$ surrogates for each field. In Figure~14 of the main text, the dashed curve
is the $95$th percentile of those surrogates, scale by scale. Fields (b) and (c)
sit above it across the summary window: at every scale we can measure, their
agreement with Hi-GAL is stronger than random phases produce. Field (a) stays
below it. \Cref{tab:phase-null} reports the test itself, which is on the coherence
averaged over the window.

\begin{table}[t]
\centering
\caption{Phase-randomization test, $N=2{,}000$ surrogates per field. $r$ counts
surrogates reaching the observed coherence; $\widehat p=(r+1)/(N+1)$. The null
mean is far from zero because $\widehat\Gamma$ is a squared modulus and cannot
average to zero over finitely many modes, so significance is read against the
null distribution and never as $\rho^2$ divided by its standard error. We run this test on a single draw from the posterior at the selected checkpoint.}
\label{tab:phase-null}
\begin{tabular}{lccccc}
\toprule
Field & $\widehat\Gamma_{\mathrm{obs}}$ & Null mean $\pm$ sd & $(\widehat\Gamma_{\mathrm{obs}}-\mu_0)/\sigma_0$ & $r$ & $\widehat p$ \\
\midrule
(a) $\ell=293.6^\circ$ & $0.043$ & $0.027\pm0.015$ & $1.1$  & $246$ & $0.12$ \\
(b) $\ell=293.3^\circ$ & $0.342$ & $0.029\pm0.015$ & $20.6$ & $0$   & $<5\times10^{-4}$ \\
(c) $\ell=290.2^\circ$ & $0.300$ & $0.032\pm0.016$ & $16.9$ & $0$   & $<5\times10^{-4}$ \\
\bottomrule
\end{tabular}
\end{table}

Fields (b) and (c) show compelling evidence for coherence: no surrogate of $2{,}000$ came near either observed
value. Field (a) does not. Its observed coherence was matched or exceeded by $246$ surrogates, making it an ordinary outcome under the null, and we do not read
it as evidence of coherence.

\section{Further Experiments}

\begin{figure}[t]
\centering
\includegraphics[width=\linewidth]%
    {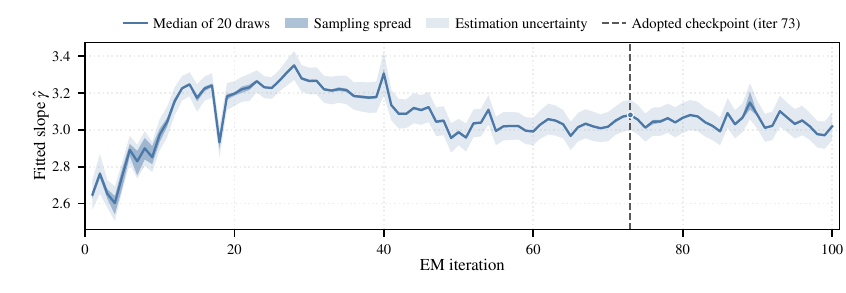}
  \caption{Fitted slope $\hat{\gamma}$ over EM iterations. The line shows the median across $20$ independent draws per checkpoint. Bands are central $68\%$ intervals: sampling spread is variation across draws, and estimation uncertainty is each draw's standard error on $\hat{\gamma}$ from fitting its binned power spectrum. Estimates start between $2.60$ and $3.35$ and stabilize near $3.10$.}
  \label{fig:gamma-history}
\end{figure}

We expand on the experiments of Sections~6.5 and~6.6 of the main text. \Cref{fig:gamma-history} displays the fitted slope $\hat{\gamma}$ across EM iterations, starting at $2.60$, reaching a maximum of $3.35$, and finally stabilizing around $3.10$.

\begin{figure}[t]
\centering
\includegraphics[width=\linewidth]{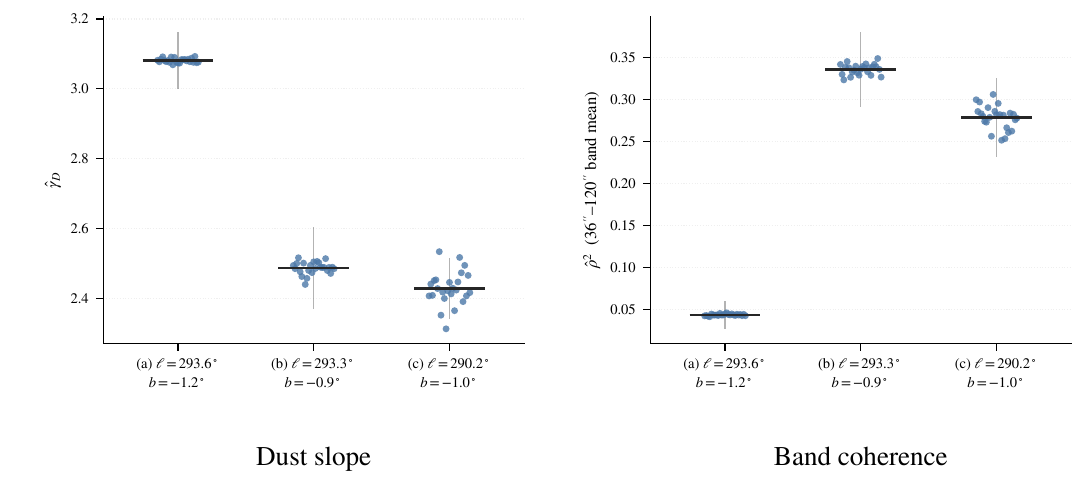}
\caption{Summary statistics for $25$ independent draws of our background estimate from the approximate posterior. Each dot is one draw for the same exposure from the same trained model; the horizontal rule is the mean over the draws. \emph{Left:} the power-spectrum slope $\hat{\gamma}_D$. \emph{Right:} the mean coherence with Hi-GAL within the summary window $[36'',120'']$.}
\label{fig:seed-dispersion}
\end{figure}

Diffusion models enable us to efficiently draw background estimates from the approximate posterior. We therefore examine how the summary statistics in Table~3 in the main text vary across independent draws (\Cref{fig:seed-dispersion}). As expected, the sdraw-by-draw pread of power-spectrum slopes and coherence across draws grows with source density, reflecting greater background uncertainty from the diffusion model. Drawing spread doesn't include spectral fitting spread, which can dominate the sampling term. 

\begin{figure}[htbp]
\centering
\includegraphics[width=\linewidth]{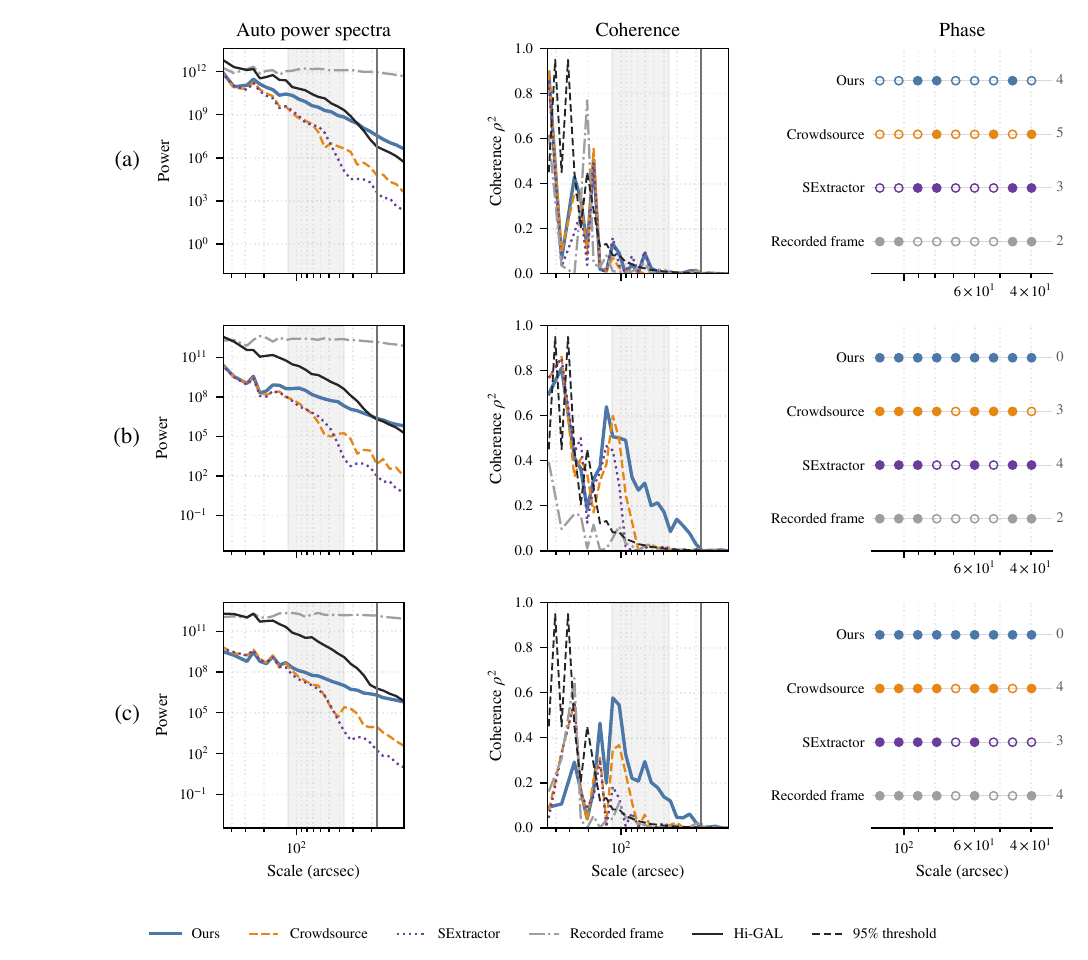}
\caption{Power-spectrum, coherence, and phase statistics of several background modeling methods. In rows (b) and (c), Crowdsource and SExtractor present abrupt drops in coherence below certain scales, consistent with their low-pass filtering behavior. Only our method identifies significant coherence with Hi-GAL at smaller scales.}
\label{fig:competitors}
\end{figure}

\Cref{fig:competitors} complements Figure~14 in the main text by adding the measured statistics of Crowdsource, SExtractor, and the recorded frame. Within the summary window, only our method shows significant coherence with Hi-GAL across all scales in fields (b) and (c). Crowdsource and SExtractor present abrupt drops in coherence with Hi-GAL, consistent with their low-pass filtering behavior.

\FloatBarrier
\bibliographystyle{imsart-nameyear}
\bibliography{bibliography}